\documentclass[aps,prl,twocolumn,superscriptaddress]{revtex4-2}

\usepackage{amsthm}
\usepackage{amsmath,bm}
\usepackage{amssymb}
\usepackage{amsfonts}
\usepackage{graphicx}
\usepackage{txfonts}
\usepackage{xcolor}
\usepackage{float}
\newcommand{\abs}[1]{\left\lvert #1 \right\rvert}
\newcommand{\bra}[1]{\langle #1|}
\newcommand{\ket}[1]{|#1\rangle}

\usepackage[colorlinks=true,linkcolor=blue,citecolor=blue,urlcolor=blue]{hyperref}

\begin{document}

\title{Metrological rank of non-Gaussian quantum states}

\author{Jiajie Guo}
\affiliation{State Key Laboratory for Mesoscopic Physics, School of Physics, Frontiers Science Center for Nano-optoelectronics, $\&$ Collaborative
Innovation Center of Quantum Matter, Peking University, Beijing 100871, China}

\author{Manuel Gessner}
\email{manuel.gessner@uv.es}
\affiliation{Instituto de Física Corpuscular (IFIC), CSIC-Universitat de València and Departament de Física Teòrica, UV, Avinguda Vicent Andrés Estellés, 19, E-46100 Burjassot (València), Spain}

\author{Qiongyi He}
\email{qiongyihe@pku.edu.cn}
\affiliation{State Key Laboratory for Mesoscopic Physics, School of Physics, Frontiers Science Center for Nano-optoelectronics, $\&$ Collaborative Innovation Center of Quantum Matter, Peking University, Beijing 100871, China}
\affiliation{Collaborative Innovation Center of Extreme Optics, Shanxi University, Taiyuan, Shanxi 030006, China}
\affiliation{Peking University Yangtze Delta Institute of Optoelectronics, Nantong, Jiangsu 226010, China} 
\affiliation{Hefei National Laboratory, Hefei 230088, China}

\begin{abstract}
Non-Gaussian quantum states hold substantial advantages in a variety of quantum technologies, with quantum metrology being one of the most active fields.
Here we propose the concept of metrological rank to characterize non-Gaussian probe states by the readout cost required to access the full sensitivity.
We provide a geometric interpretation of the metrological rank, connecting readout complexity to the structure of optimal observables.
By benchmarking our approach in both continuous and discrete variables, we establish a connection between the readout cost and non-Gaussian cost of state generation, and demonstrate that states of comparable sensitivity can exhibit distinct metrological ranks.
Our results provide an operational quantifier to characterize the non-Gaussian properties in metrological tasks and pave the way for developing numerous quantum protocols beyond the Gaussian regime.
\end{abstract}

\maketitle

\textbf{Introduction.---}
As a well-developed platform for quantum information processing, Gaussian states have been extensively explored owing to their deterministic preparation in experiments and their tractable description in terms of first and second moments~\cite{BraunsteinRMP2005,SerafiniBook2017,AdessoOSID2014,WeedbrookRMP2012,WangPR2007,AlessandroArXiv2005,JonatanArXiv2022}.
However, non-Gaussian states constitute a much broader class of quantum states and are regarded as valuable resources for the next-generation quantum technologies~\cite{UlrikNp2015,MattiaPRXQ2021,FabianNC2019}: They are indispensable for universal quantum computation~\cite{MariPRL2012,TakagiPRA2018,AlbarelliPRA2018,ChabaudPRL2023}, entanglement distillation~\cite{EisertPRL2002, Giedke2002, Fiurasek2002}, and Bell inequality violations~\cite{Banaszek1998}, and offer significant advantages in a range of quantum tasks, including secure quantum communication~\cite{Jaehaknpj2019}, quantum error correction~\cite{CampagneNature2020}, and quantum-enhanced sensing~\cite{PezzeRMP2018,Guonpj2026,GuoPRA2024}.
These prospects have stimulated rapid experimental progress in the generation and manipulation of non-Gaussian states across diverse platforms~\cite{LarsenNature2025,LiuPRL2022,DengNP2024,MatsosPRL2024,HelmutScience2014}, laying a solid foundation for their systematic investigations and practical applications.

Exploiting these promising resources requires valid approaches for state characterization, which is substantially more challenging for non-Gaussian states than for their Gaussian counterparts~\cite{MattiaPRXQ2021,ChabaudPRXQ2021}.
From geometric perspective, non-Gaussianity measures based on the Hilbert-Schmidt distance~\cite{GenoniPRA2007}, the quantum relative entropy~\cite{MarianPRA2013,GenoniPRA2008}, and the Wehrl entropy~\cite{IvanQIP2012} are proposed to quantify the deviation between a state and a reference Gaussian state.
Meanwhile, some non-Gaussian quantifiers carry a direct operational meaning.
Wigner negativity, a necessary ingredient for achieving a quantum advantage in continuous-variable quantum computing, is an indicator of non-classicality~\cite{KenfackJOB2004,FrancescoPRA2018,MariPRL2012,LinPRL2026}.
The stellar rank, corresponding to the minimum number of photon additions required to prepare a pure state from the vacuum using Gaussian unitaries, quantifies the non-Gaussian cost of state generation~\cite{ChabaudPRL2020}.
These quantifiers capture different aspects of non-Gaussianity, whose relevance depends on the quantum task under consideration.

In quantum metrology, some non-Gaussian states can surpass the Gaussian sensitivity limit, including cubic-phase states~\cite{GuoArXiv2025} and higher-order squeezed states~\cite{HachuelPRR2026} in continuous-variable (CV) systems, and Dicke states~\cite{QuensenNP2026,LuoScience2017} and NOON states~\cite{CaoNature2024,RanNature2024,GuoCatPRA2023} in discrete-variable (DV) systems. 
Their metrological potential is typically quantified by the quantum Fisher information (QFI), which sets the ultimate sensitivity attainable under an optimal measurement~\cite{BraunsteinPRL1994}.
However, the QFI alone does not reveal the achievable sensitivity under a given detection strategy.
For Gaussian states, linear observables are sufficient to attain the QFI, whereas non-Gaussian probes generally require access to higher-order moments. 
The minimum measurement order required to attain the QFI thus depends on the state and provides an operational quantifier of non-Gaussianity: an order greater than one reveals non-Gaussianity through the increased complexity of the optimal measurement.

In this work, we propose the concept of metrological rank, defined as the minimum order of measurements required to extract the ultimate sensitivity in moment-based estimation.
Operationally, it quantifies the readout cost of a probe, complementing the maximum metrological potential given by the QFI.
We provide a geometric interpretation of this rank in terms of the intersection between the accessible measurements space and the set of optimal observables.
In CV systems, we prove that pure states of finite stellar rank have bounded metrological rank, while those of infinite stellar rank can be further distinguished by our quantifier. Therefore, a higher non-Gaussian cost of state generation does not necessarily imply a higher readout cost.
In DV systems, we demonstrate that probes with comparable sensitivities can differ significantly in their readout costs. 
Our results provide new insight into non-Gaussianity from metrological perspective, and offer guidance for the experimental choice of both quantum probes and measurement strategies.

\vspace{2mm}
\textbf{Phase estimation and the squeezing parameter.---}
In a phase estimation protocol, an unknown parameter $\theta$ is imprinted on the probe state $\rho$ by a generator $\hat{G}$, yielding $\rho_\theta= e^{-i\hat{G} \theta} \rho e^{i\hat{G} \theta}$.
For an unbiased estimator $\theta_{\rm est}$ based on $\mu$ independent measurements, the sensitivity is fundamentally limited by the quantum Cram$\acute{\text{e}}$r-Rao bound $\text{Var}[\theta_{\mathrm{est}}]\geq(\mu F_Q[\rho,\hat{G}])^{-1}$, where the quantum Fisher information (QFI) $F_Q[\rho,\hat{G}]$ quantifies the ultimate sensitivity of the probe~\cite{BraunsteinPRL1994}. 
The routinely-used method of moments estimates $\theta$ from the sample mean of an observable $\hat{M}$ measured on $\rho_\theta$. For $\mu\gg 1$, the resulting phase uncertainty is $\text{Var}[\theta_\mathrm{est}] = \chi^2[\rho,\hat{G},\hat{M}]/\mu$, with the squeezing parameter~\cite{ManuelPRL2019}
\begin{align} \label{eq:chi2}
\chi^2[\rho,\hat{G},\hat{M}] = \frac{\text{Var}[\rho,\hat{M}]}{\abs{\langle [\hat{G},\hat{M}] \rangle_{\rho}}^2}.
\end{align}
Its inverse provides a lower bound on the ultimate sensitivity, $\chi^{-2}[\rho,\hat{G},\hat{M}]\leq F_Q[\rho,\hat{G}]$~\cite{Holevo1974,BraunsteinPRL1994,Hotta2004,Pezze2009,HofmannPRA2009,Zhong2014,FlorianPRA2015,ManuelPRL2019}.

In practice, how closely $\chi^{-2}$ approaches the QFI depends on the accessible observables. 
Linear measurements, such as quadrature operators $\{\hat{x},\hat{p}\}$ or collective spin observables $\{\hat{S}_x,\hat{S}_y,\hat{S}_z\}$, can fully extract Gaussian sensitivity and are routinely performed in experiments~\cite{WeedbrookRMP2012,AdessoOSID2014,WangPR2007,AlessandroArXiv2005,PezzeRMP2018}.
Beyond the Gaussian regime, however, higher-order measurements are generally required.
With $\mathbf{M}_{(k)}$ the set of accessible observables up to $k$-th order and $\mathbf{G}$ the given set of generators, the maximum sensitivity achievable at $k$-th order is
\begin{align}
\chi_{(k)}^{-2}[\rho, \mathbf{G}, \mathbf{M}_{(k)}] :=\max_{\hat{G} \in \mathrm{span}(\mathbf{G}), \hat{M} \in \mathrm{span}(\mathbf{M}_{(k)}) }\chi^{-2}[\rho,\hat{G},\hat{M}].
\end{align}
Since $\mathbf{M}_{(k)}\subset\mathbf{M}_{(k+1)}$, these parameters follow a hierarchy, $\chi_{(1)}^{-2} \leq \chi_{(2)}^{-2}\leq \cdots \leq F_Q[\rho, \mathbf{G}]$, with $F_Q[\rho, \mathbf{G}]:= \max_{\hat{G} \in \mathrm{span}(\mathbf{G})} F_Q[\rho,\hat{G}]$~\cite{ManuelPRL2019}.

\vspace{2mm}
\textbf{The metrological rank.---}
The hierarchy shows that higher-order measurements can improve the achievable sensitivity at the cost of increased readout complexity.
This naturally raises a crucial question of at which order of this hierarchy the moment-based sensitivity reaches the QFI, i.e., $\chi^{-2}_{(k)}= F_Q$. 
We define this minimal order as the metrological rank,
\begin{align}\label{eq:MMrank}
k^{\star}(\rho,\mathbf{G}) := \min\Big\{k:\ \chi_{(k)}^{-2} [\rho, \mathbf{G}, \mathbf{M}_{(k)}] = F_Q[\rho,\mathbf{G}]\Big\},
\end{align}
For linear encoding, Gaussian states have $k^{\star}=1$, whereas non-Gaussian states generally need nonlinear observables for the full sensitivity.
Therefore, the metrological rank reflects the non-Gaussianity of a state from a metrological perspective. 
Operationally, it quantifies the readout cost of fully exploiting a probe, since estimating higher-order moments requires more detection statistics.

As exact saturation is sometimes hard to verify in practice, we also introduce the numerically tractable $\epsilon$-rank with tolerance $\epsilon \ll 1$,
\begin{align}\label{eq:MMerank}
k_{\epsilon}^{\star}(\rho,\mathbf{G}) := \min\Big\{k:\ \chi_{(k)}^{-2} [\rho, \mathbf{G}, \mathbf{M}_{(k)}] \geq (1-\epsilon) F_Q[\rho,\mathbf{G}]\Big\}.
\end{align}
This approximate rank can be efficiently evaluated using the matrix methods~\cite{ManuelPRL2019} (see SM~\cite{SM} Sec.~I).

\vspace{2mm}
\textbf{Geometric interpretation of optimal measurements.---} 
To identify $k^{\star}$ systematically, we now investigate the geometric structure of optimal observables that saturate the QFI (see details in SM~\cite{SM} Sec. II).
Attaining the fundamental sensitivity is essential in quantum metrology~\cite{Holevo1974,BraunsteinPRL1994,Hotta2004,Pezze2009,HofmannPRA2009,Zhong2014,FlorianPRA2015,ManuelPRL2019}. 
For a given state $\rho$ and generator $\hat{G}$, the saturation equality $\chi^{-2}[\rho,\hat{G},\hat{M}]=F_Q[\rho,\hat{G}]$ holds if and only if~\cite{BraunsteinPRL1994,Zhong2014,FlorianPRA2015}
\begin{align} \label{eq:T2}
\left( \hat{M} - \langle \hat{M} \rangle \right) \sqrt{\rho} = b \hat{L} \sqrt{\rho} ,
\end{align}
where $\hat{L}$ is the symmetric logarithmic derivative (SLD) operator and $b$ is a nonzero real constant. 
Denoting the projectors onto the support of $\rho$ and its orthogonal complement by $\hat{\Pi}$ and $\hat{\Pi}^{\perp}=\hat{I}-\hat{\Pi}$, respectively, we express $\hat{L}$ in block form as
\begin{align}
\hat{L} &= \left( \begin{matrix}
    \hat{L}_{\rm ss} & \hat{L}_{\rm so}  \\
    \hat{L}_{\rm os} & \hat{L}_{\rm oo}
\end{matrix} \right) = \left( \begin{matrix}
    \hat{\Pi} \hat{L} \hat{\Pi} & \hat{\Pi} \hat{L} \hat{\Pi}^{\perp} \\
    \hat{\Pi}^{\perp} \hat{L} \hat{\Pi} & \hat{\Pi}^{\perp} \hat{L} \hat{\Pi}^{\perp}
\end{matrix} \right).
\end{align}
Eq.~\eqref{eq:T2} is satisfied if the measurement takes the form
\begin{align} \label{eq: notfullrank}
\hat{M} - \langle \hat{M} \rangle   = b \left( \begin{matrix}
    \hat{L}_{\rm ss} & \hat{L}_{\rm so} \\
    \hat{L}_{\rm os} & \hat{A}
\end{matrix} \right),
\end{align}
where $\hat{A}$ is an arbitrary Hermitian block, whose effects in the orthogonal complement $\hat{\Pi}^{\perp}$ remains unconstrained.
To modify the SLD by this adjustable term, we introduce a Hermitian operator $\hat{A}':=(\hat{M}-\langle\hat{M}\rangle)/b-\hat{L}$, with a possible nonzero block $\hat{A}-\hat{L}_{\rm oo}$.
It forms the set of optimal observables, $\mathbf{O}:= \{ \hat{L}+\hat{A}': \hat{A}'=\hat{A}'^{\dagger}, \hat{A}'\sqrt{\rho}=0 \}$.
The metrological rank $\tilde{k}^{\star}$ for a given generator $\hat{G}$ is thus given by
\begin{align} \label{eq: geoT2}
\tilde{k}^{\star}(\rho,\hat{G}) = \min\{k: \text{span} (\{\hat{I}\} \cup\mathbf{M}_{(k)}) \cap \mathbf{O}  \neq \emptyset \},
\end{align}
where the identity $\hat{I}$ is included to allow for constant shifts of observables.
Geometrically, $\tilde{k}^{\star}$ is the lowest order at which the accessible observable space intersects the set of optimal observables.
Even when the given SLD operator has a complex structure, $\hat{A}'$ may simplify the optimal operator to a lower order.

\begin{figure*}[t]
	\begin{center}
		\includegraphics[width=\textwidth]{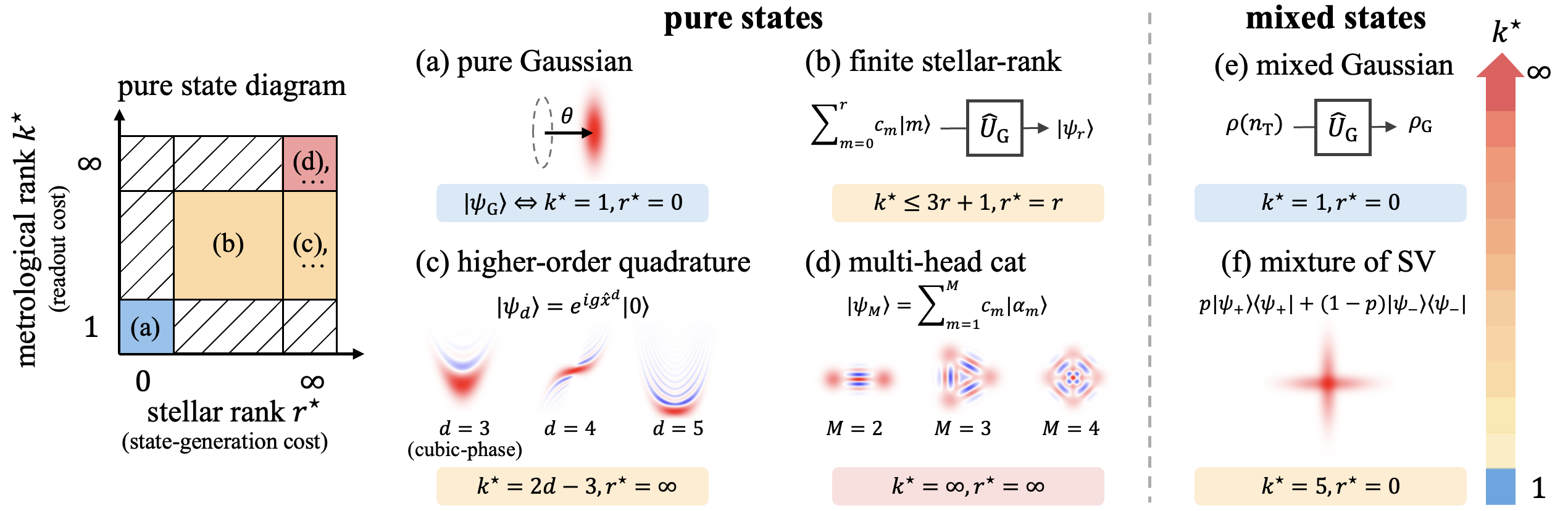}
	\end{center}
	\caption{Metrological rank $k^{\star}$ and stellar rank $r^\star$ in CV displacement sensing. For pure states, we investigate (a) Gaussian states $|\psi_{\rm G} \rangle= \hat{U}_{\rm G} |0\rangle$, (b) states of finite stellar rank $|\psi_r\rangle = \hat{U}_{\rm G} \sum_{m=0}^r c_m |m\rangle$, (c) states generated by the higher-order quadrature interaction $|\psi_d\rangle=e^{ig \hat{x}^d}|0\rangle$, and (d) multi-head cat states $|\psi_M\rangle = \sum_{m=1}^M c_m |\alpha_m\rangle$. The left diagram compares the two non-Gaussian ranks, $k^{\star}$ for the readout cost and $r^\star$ for the non-Gaussian cost of state generation. For mixed states with $r^\star=0$, we consider (e) mixed Gaussian states and (f) a classical mixture of squeezed vacuum (SV) states. }
	\label{fig:CV}
\end{figure*}

For a pure state $|\psi\rangle$, the geometric picture in operator space reduces to the one in state space. Specifically, Eq.~\eqref{eq:T2} becomes~\cite{BraunsteinPRL1994,Zhong2014,FlorianPRA2015,HofmannPRA2009}
\begin{align} \label{eq:T1}
\left( \hat{M} - \langle \hat{M} \rangle \right) |\psi\rangle = i c \left( \hat{G} - \langle \hat{G} \rangle \right) |\psi\rangle,
\end{align}
with $c=-2b$. The QFI is determined by the orthogonal component of the state derivative, $F_Q[|\psi_{\theta}\rangle] = 4 {}_\perp\langle\partial_\theta\psi_\theta
|\partial_\theta\psi_\theta\rangle_\perp$, where $|\partial_{\theta} \psi_{\theta} \rangle_\perp |_{\theta=0} = -i  ( \hat{G} - \langle \hat{G} \rangle ) |\psi\rangle$.
Introducing the space determined by the accessible operators, $\mathcal{V}_{(k)}:= \text{span}\{ (\hat{M} -\langle \hat{M} \rangle) |\psi\rangle: \hat{M} \in \mathbf{M}_{(k)} \} $, we obtain 
\begin{align} \label{eq: geoT1}
\tilde{k}^{\star}(|\psi\rangle,\hat{G}) = \min\{k: |\partial_{\theta} \psi_{\theta} \rangle_{\perp} |_{\theta=0} \in  \mathcal{V}_{(k)}\}.
\end{align}
Intuitively, it quantifies the minimum measurement order required for the space of accessible observable to reproduce the tangent direction of the parameter encoding.

The metrological rank $k^{\star}(\rho,\mathbf{G})$ in Eq.~\eqref{eq:MMrank} is obtained if an optimal generator is considered, i.e., $k^{\star}(\rho,\mathbf{G})= \tilde{k}^{\star}(\rho,\hat{G}_{\rm opt})$ where $F_Q(\rho,\mathbf{G}) = F_Q(\rho, \hat{G}_{\rm opt})$ and $\hat{G}_{\rm opt} \in \text{span}(\mathbf{G})$.
In the following, we benchmark it in both CV and DV platforms, focusing on linear generators $\mathbf{G} = \mathbf{G}_{(1)}$ and writing $k^{\star}(\rho)=k^{\star}(\rho,\mathbf{G}_{(1)})$.

\vspace{2mm}
\textbf{Displacement sensing in continuous-variable systems.---}
We first consider sensing the displacement amplitude in CV systems with the quadrature generators $\mathbf{G} = \mathbf{G}_{(1)} = \{\hat{x},\hat{p}\}$, which leads to a phase-space displacement tangent to $\hat{G}$. The $k$-th order measurement set is $\mathbf{M}_{(k)} = \{ \mathcal{S}( \hat{x}^a \hat{p}^b ) \big| a,b \in \mathbb{N}, 1\leq a+b \leq k  \}$, where $\mathcal{S}( \hat{x}^a \hat{p}^b )$ denotes the fully symmetrized operator running over all permutations of the $(a,b)$ entries.

Non-Gaussianity in CV settings has been routinely characterized by the stellar rank $r^{\star}$, which quantifies the non-Gaussian cost of state generation~\cite{ChabaudPRL2020}. For a pure state, it corresponds to the number of zeros of the Husimi $Q$ function, and refers to the minimum number of photon additions required to prepare a pure state from the vacuum using Gaussian unitaries. 
In contrast, the metrological rank $k^{\star}$ quantifies non-Gaussianity in terms of the readout cost, i.e., the minimum measurement order needed to extract the full metrological potential of a state. 
We compare two non-Gaussian quantifiers in Fig.~\ref{fig:CV}, and provide detailed proofs in SM~\cite{SM} Sec. III.

While Gaussian unitaries $\hat{U}_{\rm G}$ are known to leave $r^{\star}$ invariant~\cite{ChabaudPRL2020}, we now investigate their effects on $k^{\star}$.
$\hat{U}_{\rm G}$ maps $\text{span}\{ \hat{x},\hat{p},\hat{I} \}$ onto itself, and thus does not introduce higher-order terms into the given sets $\mathbf{G}$ and $\mathbf{M}_{(k)}$. 
Since $\chi^{-2}$ and $F_Q$ are invariant when state, generator, and observable are transformed jointly, the effect of $\hat{U}_{\rm G}$ on the rank ${\tilde{k}}^{\star}$ for a specific generator is given by
\begin{align}\label{eq:UG}
\tilde{k}^{\star}(\hat{U}_{\rm G}\rho\hat{U}_{\rm G}^\dagger,\hat{G})=\tilde{k}^{\star}(\rho,\hat{U}_{\rm G}^\dagger\hat{G}\hat{U}_{\rm G}).
\end{align}
A Gaussian unitary thus merely changes the direction of the displacement to be sensed.

\begin{figure*}[t]
	\begin{center}
		\includegraphics[width=\textwidth]{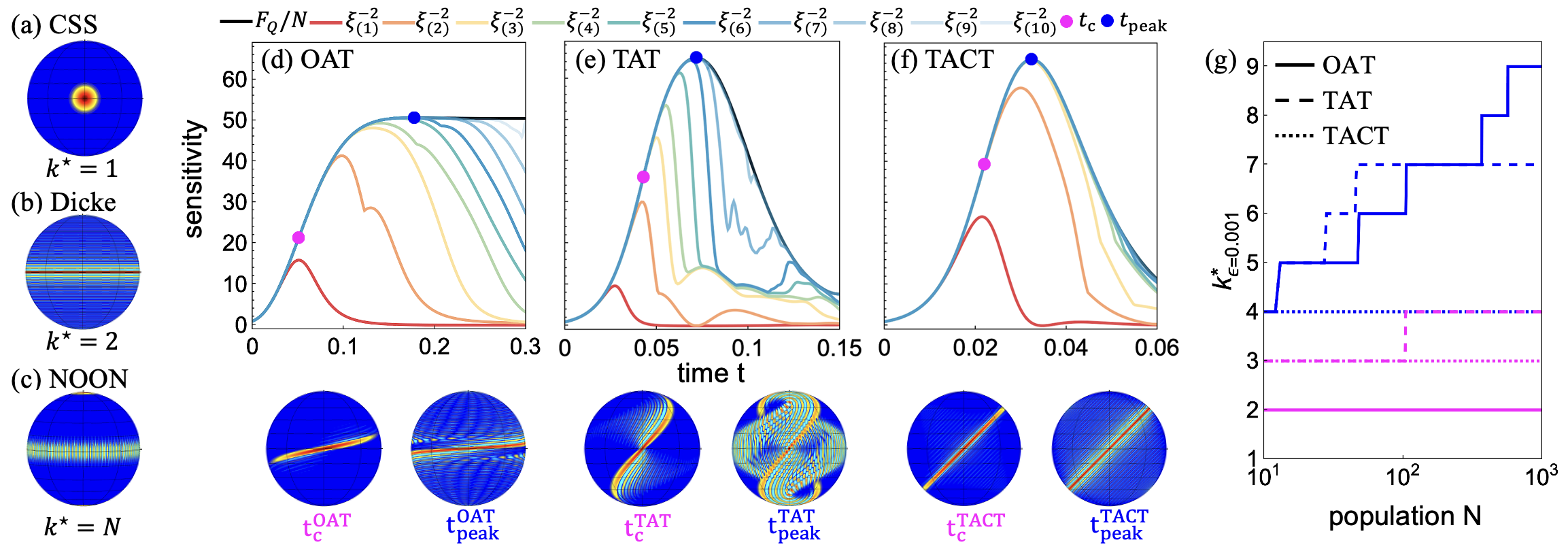}
	\end{center}
	\caption{Metrological ranks $k^{\star}$ and $k^{\star}_{\epsilon}$ in collective spins. For a total atom number $N=100$ and nonlinear strength $\chi_{\rm int}=1$, we present Wigner plots and the exact ranks, (a) $k^{\star}=1$ for CSS states, (b) $k^{\star}=2$ for Dicke states, and (c) $k^{\star}=N$ for NOON states. Then we plot the nonlinear spin squeezing coefficient $\xi_{(k)}^{-2}:= \chi_{(k)}^{-2}/N$ and ultimate sensitivity $F_Q/N$ as functions of times $t$ for (d) OAT, (e) TAT, and (f) TACT states, respectively. The $\epsilon$-tolerant ranks at two times, $t_{\rm c}$ for $\partial^2_t F_Q(t) = 0$ (i.e., the maximum increasing rate), and $t_{\rm peak}$ for $\partial_t F_Q(t) = 0$ (i.e., the first peak) are plotted in (g). }
	\label{fig:spin}
\end{figure*}

\vspace{1mm}
\textit{Pure states.---} We establish a connection between two non-Gaussian ranks for pure CV states in the left diagram in Fig.~\ref{fig:CV}.

At the lowest level, we show that $k^{\star}(|\psi\rangle)=1$ if and only if $|\psi\rangle$ is Gaussian, i.e., $r^{\star}(|\psi\rangle)=0$.
This comes from the facts that linear observables suffice for Gaussian states, and Eq.~\eqref{eq:T1} with a linear measurement admits only Gaussian states as its solutions.
Therefore, the two hierarchies share the same lowest level with pure Gaussian states.

Beyond the Gaussian regime, any pure state with a finite stellar rank $r$ takes the form, 
\begin{align}
|\psi_r\rangle = \hat{U}_{\rm G}\sum_{m=0}^r c_m |m\rangle,
\end{align}
where $c_r \neq 0$. Due to Eq.~\eqref{eq:UG}, the analysis on the rank can rely solely on its core $\sum_{m=0}^r c_m |m\rangle$. 
By explicitly constructing an observable of polynomial degree at most $3r+1$ that satisfies Eq.~\eqref{eq: geoT1} for any linear generator, we establish the upper bound $k^{\star}(|\psi_r\rangle)\leq 3r+1$.
This indicates that a finite non-Gaussian cost of state generation guarantees a bounded readout cost, although the two ranks may exhibit distinct behaviors.
For instance, Fock states $|n\rangle$ with $n\geq 1$ have an increasing stellar rank $r^{\star} = n$ but a constant metrological rank $k^{\star}=3$~\cite{ManuelPRL2019}. A distinction is also found for other non-Gaussianity quantifiers (see SM~\cite{SM} Sec.~III.C).

For states with infinite stellar rank, the metrological rank provides a finer classification of non-Gaussianity.
Fig.~\ref{fig:CV}(c)(d) illustrates the state generated from the higher-order quadrature interaction,
\begin{align} \label{eq:highercubic}
|\psi_d \rangle = e^{i g \hat{x}^d} |0\rangle,
\end{align}
with the nonlinear strength $g>0$ and the positive integer $d \geq 3$,
and the superposition of $M\geq 2$ coherent states,
\begin{align} \label{eq:multihead}
|\psi_M \rangle &= \sum_{m=1}^M c_m |\alpha_m\rangle,
\end{align}
respectively. 
Although both states have infinite stellar ranks, their metrological ranks are quite distinct. 
For Eq.~\eqref{eq:highercubic}, $k^{\star}(|\psi_d \rangle)=2d-3$ is finite. In particular, for the cubic phase state $(d=3)$, the third-order moments are required to saturate the full sensitivity. 
Yet, the states in Eq.~\eqref{eq:multihead} has $k^{\star}(|\psi_M \rangle)= \infty$, implying no finite-order measurements can satisfy Eq.~\eqref{eq: geoT1}.

\textit{Mixed states.---} For mixed states $\rho$, the stellar rank is defined by $r^{\star}(\rho)= \inf_{p_i, \psi_i} \sup_i r^{\star} (|\psi_i\rangle)$ over all pure-state decompositions $\rho = \sum_i p_i |\psi_i\rangle \langle \psi_i|$~\cite{ChabaudPRL2020}, so any mixture of Gaussian states retains $r^\star =0$.
We study two such states in Fig.~\ref{fig:CV}(e)(f).
Any mixed Gaussian state, which can be expressed by $\rho_{\rm G}= \hat{U}_{\rm G} \rho(n_{\rm T}) \hat{U}_{\rm G}^\dagger$ with a thermal state $\rho(n_{\rm T})$ of population $n_T$, has $k^{\star}(\rho_{\rm G})=1$, since linear measurements can satisfy Eq.~\eqref{eq: geoT2}.
By contrast, the classical mixture of two orthogonally squeezed vacuum (SV) states, $\rho_{\rm c-SV}=p|\psi_+\rangle \langle \psi_+ | + (1-p)|\psi_-\rangle \langle \psi_- |$, where $|\psi_{\pm} \rangle = e^{\pm s(\hat{a}^2 - \hat{a}^{\dagger 2})/2}|0\rangle$ represent the SV states with $s>0$ and $0<p<1$, has $k^{\star}(\rho_{\rm c-SV})=5$. 
Here, the two branches $|\psi_{\pm}\rangle$ call for optimal linear measurements in orthogonal directions, making a single linear measurement insufficient.
Therefore, this example shows that, in contrast to $r^{\star}$, the metrological rank $k^{\star}$ is not invariant under classical mixture.

\vspace{2mm}
\textbf{Rotation sensing in collective spin ensembles.---} 
We then benchmark the metrological ranks in spin ensembles. $N$ spin-$1/2$ particles can be characterized by collective spin observables $\hat{S}_\alpha= \sum_{i=1}^N \hat{\sigma}_\alpha^{(i)}/2$, with Pauli matrices $\hat{\sigma}_{\alpha}^{(i)}$ and $\alpha= x,y,z$.
A linear generator from $\mathbf{G}= \mathbf{G}_{(1)} =\{\hat{S}_x, \hat{S}_y, \hat{S}_z\}$ rotates the Bloch sphere around the $\hat{G}$ axis.
The measurement set, $\mathbf{M}_{(k)} = \{ \mathcal{S}( \hat{S}_x^a \hat{S}_y^b \hat{S}_z^c ) \big| a,b,c \in \mathbb{N}, 1\leq a+b+c \leq k  \}$, contains all symmetrized collective spin observables of at most $k$-th order. 

Figs.~\ref{fig:spin}(a)-(c) show representative states with exact ranks $k^{\star}$.
A coherent spin state (CSS) $|\psi_{\rm CSS}\rangle$, with all spins polarized along the same direction, has $F_Q(|\psi_{\rm CSS}\rangle)=N$ and the lowest level $k^{\star}(|\psi_{\rm CSS}\rangle)=1$.
Dicke states $|\psi_{\rm Dicke} \rangle = |K\rangle$  ($0<K<N$), with $K$ spins up and $N-K$ down, reach $F_Q (|\psi_{\rm Dicke} \rangle) = N+ 2K(N-K)$, showing a Heisenberg scaling for any $K \propto N$. Their metrological rank, $k^{\star}(|\psi_{\rm Dicke} \rangle)=2$~\cite{FlorianPRA2015}, however, is independent of both $K$ and $N$.
The NOON state $|\psi_{\rm NOON} \rangle = (|0\rangle + |N\rangle)/\sqrt{2}$ is known as the optimal probe attaining the Heisenberg limit, $F_Q(|\psi_{\rm NOON} \rangle) = N^2$. Yet, this ultimate sensitivity can only be reached at the maximum readout cost, $k^{\star}(|\psi_{\rm NOON} \rangle)=N$.
We further show that any lower-order parameters reach only the standard quantum limit, $\chi_{1<k<N}^{-2}(|\psi_{\rm NOON}\rangle)=N$.
Interestingly, although both states can attain the Heisenberg scaling by the QFI, the measurement cost of Dicke states is much lower than that of NOON states.

Since metrologically useful entangled states can be prepared through nonlinear interactions, we then investigate the $\epsilon$-rank $k^{\star}_{\epsilon}$ under three typical Hamiltonians of high experimental relevance~\cite{PezzeRMP2018}, one-axis-twisting (OAT), twist-and-turn (TAT), and two-axis counter-twisting (TACT), 
\begin{align}\label{eq:HOAT}
\hat{H}_{\rm OAT} &= \hbar \chi_{\rm int} \hat{S}_z^2 , \\ \label{eq:HTAT}
\hat{H}_{\rm TAT} &= \hbar \chi_{\rm int} \left( \hat{S}_z^2 + \frac{N}{2} \hat{S}_x \right) ,\\ \label{eq:HTACT}
\hat{H}_{\rm TACT} &= \hbar \chi_{\rm int} \left( \hat{S}_z^2 - \hat{S}_y^2 \right).
\end{align}
Initially prepared in a coherent spin state polarized along $x$ direction, the probe evolves into $|\psi_{\beta} (t) \rangle = e^{-i \hat{H}_{\beta} t/\hbar } |\psi_x \rangle$. 
Fig.~\ref{fig:spin} (d)-(f) shows $F_Q/N$ and the analytically optimized nonlinear coefficients $\xi_{(k)}^{-2}:=\chi_{(k)}^{-2}/N$.
At short times, the Hamiltonians produce near-Gaussian spin states, and all sensitivities converge. 
As $t$ increases, the states are driven into highly non-Gaussian regimes, and the nonlinear coefficients $\xi_{(k)}^{-2}$ gradually fail to approach the QFI, revealing a hierarchy $\xi_{(1)}^{-2}\leq \xi_{(2)}^{-2}\leq \cdots \leq F_Q/N$.

To quantify the non-Gaussianity during these evolutions, we compare the three dynamics through $k^{\star}_{\epsilon=0.001}$ in Eq.~\eqref{eq:MMerank} at two representative times. $t_{\rm c}$ denotes where the QFI grows fastest, i.e., $\partial_{t}^2 F_Q = 0$, and $t_{\rm peak}$ refers to its first peak, i.e., $\partial_{t} F_Q = 0$.
We plot metrological ranks as functions of population $N$ in Fig.~\ref{fig:spin}(g). 
At $t_{\rm c}$, the OAT and TACT states are close to spin squeezed states, with constant ranks $k^{\star}_{\epsilon}(|\psi_{\rm OAT} (t_{\rm c} ) \rangle ) = 2$ and $k^{\star}_{\epsilon}(|\psi_{\rm TACT} (t_{\rm c} ) \rangle ) = 3$ over the region considered.
For TAT states, the rotation term $\hat{S}_x$ in Eq.~\eqref{eq:HTAT} and the OAT interaction jointly drive the state into a twisted shape, thereby leading to the largest rank $k^{\star}_{\epsilon}(|\psi_{\rm TAT} (t_{\rm c} ) \rangle ) = 4$ for large $N$.
At $t_{\rm peak}$, non-Gaussian characteristics, such as fine fringes, become more significant in Wigner functions, resulting $k^{\star}_{\epsilon} (|\psi_{\beta} (t_{\rm peak})) > k^{\star}_{\epsilon} (|\psi_{\beta} (t_{\rm c}))$ for all three dynamics.
The TACT state is squeezed along a fixed direction, and has an $N$-independent rank $k^{\star}_{\epsilon}(|\psi_{\rm TACT} (t_{\rm peak}) \rangle)=4$, which is the lowest of the three.
By contrast, $k^{\star}_{\epsilon}(t_{\rm peak})$ grows with $N$ for both OAT and TAT states, and the former shows the highest rank for large particle numbers $N\gtrsim 105$.
Although all states exhibit the Heisenberg scaling $F_Q\sim N^2$, their metrological ranks show distinct behaviors.
This quantifier characterizes the non-Gaussian features during the evolution, and complements the QFI by the readout complexity of probe states.
Furthermore, the robustness against atom loss is analyzed in SM~\cite{SM} Sec.~IV, where we observe that $k^{\star}_{\epsilon}$ increases at weak loss rates, and decays with QFI as loss grows.

\vspace{2mm}
\textbf{Conclusions.---}
We introduce the metrological rank as an operational quantifier of non-Gaussianity in quantum metrology.
Our geometric interpretation reveals that the rank is determined by the minimum measurement order required to reproduce the effect of the SLD operator on the support of the probe.
Our results for both CV and DV systems demonstrate that the readout cost serves as a complement to both the stellar rank (i.e., non-Gaussian cost of state generation) and the quantum Fisher information (i.e., maximum metrological potential).
 
Beyond quantum metrology, the underlying idea may be extended from a single party to multipartite systems, to characterize non-Gaussian correlations, including Bell correlations, EPR steering, and entanglement inseparability. 
Recent work has explored the connection between quantum metrology and various quantum correlations~\cite{SchmiedScience2016,FlorianPRA2019,YadinNC2021,GuoPRA2023,GuoPRA2026,ManuelPRA2016,TianPRL2025}. Our results thus provide a timely and powerful tool.
In conclusion, our work characterizes non-Gaussian resources in terms of the complexity of accessing them, bridging the gap between their theoretical potential and practical exploitation.

\vspace{2mm}
\textit{Acknowledgments.---}
This work is supported by National Natural Science Foundation of China (No. 12125402, No. 12534016, No. 12505010, No. 12447157), Beijing Natural Science Foundation (Grant No. Z240007), and Quantum Science and Technology-National Science and Technology Major Project (Grant No. 2024ZD0302401 and No. 2021ZD0301500). J.G. acknowledges Postdoctoral Fellowship Program of CPSF (GZB20240027), and the China Postdoctoral Science Foundation (No. 2024M760072). 
This work was funded by the project PID2023-152724NA-I00, with funding from MCIU/AEI/10.13039/501100011033 and FSE+, by the project CNS2024-154818 with funding by MICIU/AEI /10.13039/501100011033, by the project CIPROM/2022/66 with funding by the Generalitat Valenciana, and by the CSIC Interdisciplinary Thematic Platform (PTI+) on Quantum Technologies (PTI-QTEP+). This work is supported through the project CEX2023-001292-S funded by MCIU/AEI.

\bibliographystyle{apsrev4-1} 
\bibliography{Reference}

\clearpage
\newpage

\begin{widetext}

\section{Supplemental material for ``Metrological rank of non-Gaussian quantum states''}

\section{I.\quad Preliminaries and numerical methods}

\subsection{A. Quantum Fisher information}

The quantum Fisher information (QFI) quantifies the ultimate sensitivity of a probe state $\rho$ with a phase shift encoded by the phase generator $\hat{G}$, which is given by 
\begin{align}\label{SMeq:QFIgeneral}
F_Q[\rho,\hat{G}]=2\sum_{\substack{\kappa, \kappa' \\ \text{s.t. } q_{\kappa}+ q_{\kappa'} >0 }} \frac{( q_{\kappa}-q_{\kappa'} )^2}{( q_{\kappa}+ q_{\kappa'} )} |\bra{\kappa'}\hat{G}\ket{\kappa}|^2 \;,
\end{align}
where $q_{\kappa}$ are the eigenvalues of $\rho$, and $\ket{\kappa}$ the corresponding eigenvectors. 
For a given set $\mathbf{G}=\{ \hat{G}_1, \cdots, \hat{G}_K \}$, any phase generator can be expressed by $\hat{G} = \vec{n} \cdot \mathbf{G} = \sum_{i=1}^K n_i \hat{G}_i $, with a normalized real vector $\vec{n}$. The optimization over $\vec{n}$ is given by the maximum eigenvalue of the matrix
\begin{align}\label{SMeq:QFIM}
     \left[ \boldsymbol{\Gamma}_Q[\rho, \mathbf{G}] \right]_{ij} = 2 \sum_{\substack{\kappa, \kappa' \\ \text{s.t. } q_{\kappa}+ q_{\kappa'} >0 }} \frac{( q_{\kappa}-q_{\kappa'} )^2}{( q_{\kappa}+ q_{\kappa'} )} \langle \kappa' |\hat{G}_i| \kappa \rangle \langle \kappa | \hat{G}_j | \kappa' \rangle \;,
\end{align}
This yields the maximum QFI optimized over a given set $\mathbf{G}$,  $\max_{\hat{G} \in \text{span}(\mathbf{G}) } F_Q[\rho, \hat{G}]= \lambda_{\text{max}} (\boldsymbol{\Gamma}_Q [\rho, \mathbf{G} ] )$, and the corresponding eigenvector represents the optimal direction $\vec{n}_{\rm opt}$.

For pure states $\rho=|\psi\rangle\langle \psi|$, the QFI in Eq.~\eqref{SMeq:QFIgeneral} reduces to a simple form,
\begin{align}
F_Q[|\psi\rangle,\hat{G}]=4\text{Var}[|\psi\rangle, \hat{G}],
\end{align}
where $\text{Var}[|\psi\rangle, \hat{G}]$ is the variance. Accordingly, the QFI matrix in Eq.~\eqref{SMeq:QFIM} becomes a covariance matrix with the elements $\left[\boldsymbol{\Gamma}_Q [|\psi\rangle, \mathbf{G} ] \right]_{ij} = 4 \text{Cov}(\hat{G}_i, \hat{G}_j) $.

\subsection{B. Higher-order measurements}

\subsubsection{1. Quadrature observables in CV systems}

The $k$-th order measurement set in continuous-variable systems is
\begin{align}
\mathbf{M}_{(k)} = \Big\{ \mathcal{S}\left( \hat{x}^a \hat{p}^b \right) \big| a,b \in \mathbb{N}, 1\leq a+b \leq k  \Big\}.
\end{align}
Here, the fully symmetrized operator is
\begin{align}\label{SMeq:SOCV}
\mathcal{S}\left( \hat{x}^a \hat{p}^b  \right) &= \frac{a!b!}{(a+b)!} \sum_{ \mathcal{P} \in \mathcal{S}_{a,b} } \mathcal{P}\left( \hat{x}^a \hat{p}^b  \right),
\end{align}
where $\mathcal{P}\left( \hat{x}^a \hat{p}^b \right)$ runs over all permutation with $a$ number of $\hat{x}$, $b$ number of $\hat{p}$. 
For examples, the measurement sets up to $k=3$ are
\begin{align}
\mathbf{M}_{(1)} &= \{ \hat{x}, \hat{p} \} , \\ 
\mathbf{M}_{(2)} &= \Big\{ \mathbf{M}_{(1)}, \hat{x}^2, \hat{p}^2, \mathcal{S}\left( \hat{x} \hat{p} \right)  \Big\} 
= \Big\{ \mathbf{M}_{(1)}, \hat{x}^2, \hat{p}^2, \frac{\left( \hat{x} \hat{p}+ \hat{p} \hat{x} \right)}{2}  \Big\} , \\ 
\mathbf{M}_{(3)} &= \Big\{ \mathbf{M}_{(2)}, \hat{x}^3, \hat{p}^3,
\mathcal{S}\left( \hat{x}^2 \hat{p} \right), \mathcal{S}\left( \hat{x} \hat{p}^2 \right)
\Big\}
= \Big\{ \mathbf{M}_{(2)}, \hat{x}^3, \hat{p}^3,
\frac{\left( \hat{x} \hat{x} \hat{p}+ \hat{x} \hat{p} \hat{x} + \hat{p} \hat{x} \hat{x} \right)}{3} , \frac{\left( \hat{p} \hat{p} \hat{x}+ \hat{p} \hat{x} \hat{p} + \hat{x} \hat{p} \hat{p} \right)}{3}
\Big\}.
\end{align}
The total number of measurement bases in $\mathbf{M}_{(k)}$ is $k(k+3)/2$.

\subsubsection{2. Collective spin operators in spin ensembles}

The $k$-th order measurement set in atomic systems is
\begin{align}
\mathbf{M}_{(k)} = \Big\{ \mathcal{S}\left( \hat{S}_x^a \hat{S}_y^b \hat{S}_z^c  \right) \big| a,b,c \in \mathbb{N}, 1\leq a+b+c \leq k  \Big\}.
\end{align}
Here, the fully symmetrized operator is
\begin{align}\label{SMeq:SODV}
\mathcal{S}\left( \hat{S}_x^a \hat{S}_y^b \hat{S}_z^c  \right) &= \frac{a!b!c!}{(a+b+c)!} \sum_{ \mathcal{P} \in \mathcal{S}_{a,b,c} } \mathcal{P}\left( \hat{S}_x^a \hat{S}_y^b \hat{S}_z^c \right),
\end{align}
where $\mathcal{P}\left( \hat{S}_x^a \hat{S}_y^b \hat{S}_z^c \right)$ runs over all permutation with $a$ number of $\hat{S}_x$, $b$ number of $\hat{S}_y$, and $c$ number of $\hat{S}_z$.
For examples, the measurement sets up to $k=3$ are
\begin{align}\label{SMeq:Mset1}
\mathbf{M}_{(1)} &= \{ \hat{S}_x, \hat{S}_y, \hat{S}_z \} , \\ \label{SMeq:Mset2}
\mathbf{M}_{(2)} &= \Big\{ \mathbf{M}_{(1)}, \hat{S}^2_x, \hat{S}^2_y, \hat{S}^2_z, \mathcal{S}\left( \hat{S}_x \hat{S}_y \right), \mathcal{S}\left( \hat{S}_x \hat{S}_z \right), \mathcal{S}\left( \hat{S}_y \hat{S}_z \right)  \Big\} , \\ \label{SMeq:Mset3}
\mathbf{M}_{(3)} &= \Big\{ \mathbf{M}_{(2)}, \hat{S}_x^3, \hat{S}_y^3,\hat{S}_z^3, 
\mathcal{S}\left( \hat{S}^2_x \hat{S}_y \right), \mathcal{S}\left( \hat{S}^2_x \hat{S}_z \right), \mathcal{S}\left( \hat{S}_x \hat{S}_y^2 \right), \mathcal{S}\left( \hat{S}_x \hat{S}_z^2 \right), \mathcal{S}\left( \hat{S}_y^2 \hat{S}_z \right), \mathcal{S}\left( \hat{S}_y \hat{S}_z^2 \right), \mathcal{S}\left( \hat{S}_x \hat{S}_y \hat{S}_z \right)
\Big\} .
\end{align}
The total number of measurement bases in $\mathbf{M}_{(k)}$ is $k(k^2+6k+11)/6$.

\subsection{C. Nonlinear squeezing parameters}

In the moment-based estimation, the uncertainty of estimation is given by $\text{Var}[\theta_{\rm est}] = \chi^2[\rho, \hat{G}, \hat{M}]/\mu$, where $\mu \gg 1$ is the number of measurement repetitions and $\chi^2$ is the squeezing parameter given by 
\begin{align} \label{SMeq:chi2}
\chi^2[\rho,\hat{G},\hat{M}] = \frac{\text{Var}[\rho,\hat{M}]}{\abs{\langle [\hat{G},\hat{M}] \rangle_{\rho}}^2}.
\end{align}
Given sets of accessible observables $\mathbf{G}$ and $\mathbf{M}$, any phase generator and measurement can be expressed by the linear combinations $\hat{G} = \vec{n} \cdot \mathbf{G}$ and $\hat{M} = \vec{m} \cdot \mathbf{M}$ with real vectors $\vec{n}$ and $\vec{m}$, respectively. By writing $\text{Var}[\rho, \hat{M}] = \vec{m}^T \boldsymbol{\Gamma}[\rho, \mathbf{M}] \vec{m}$ and $\langle [\hat{G},\hat{M}] \rangle_{\rho}= i \vec{n}^T \mathbf{C}[\rho, \mathbf{G}, \mathbf{M}] \vec{m}$, we can express the inverse of Eq.~\eqref{SMeq:chi2} as
\begin{align}
\chi^{-2}[\rho, \hat{G}, \hat{M}] = \frac{ |\vec{n}^T  \mathbf{C}[\rho,\mathbf{G},\mathbf{M}] \vec{m} |^2}{ \vec{m}^T \boldsymbol{\Gamma}[\rho,\mathbf{M}] \vec{m} },
\end{align}
where $\mathbf{C}[\rho,\mathbf{G},\mathbf{M}]$ is the commutator matrix with elements $\left( \mathbf{C}[\rho,\mathbf{G},\mathbf{M}] \right)_{ij} = -i \langle [ \hat{G}_i, \hat{M}_j] \rangle_\rho$, and $\boldsymbol{\Gamma}[\rho,\mathbf{M}]$ is the covariance matrix with elements $\left( \boldsymbol{\Gamma}[\rho,\mathbf{M}] \right)_{ij} = \text{Cov}(\hat{M}_i,\hat{M}_j)_{\rho}$. 
The achievable sensitivity optimized over all vectors $\vec{n},\vec{m}$ is given by the maximum eigenvalue of the moment matrix~\cite{ManuelPRL2019},
\begin{align}\label{SMeq:chimax}
\chi^{-2}_{\text{opt}}[\rho,\mathbf{G},\mathbf{M}] &:= \max_{\vec{n},\vec{m}} \chi^{-2}[\rho, \hat{G}, \hat{M}] = \lambda_{\max} \left( \mathcal{M}[\rho,\mathbf{G},\mathbf{M}] \right),
\end{align}
where 
\begin{align} \label{SMeq:MomentM}
    \mathcal{M}[\rho,\mathbf{G},\mathbf{M}] = \mathbf{C}[\rho,\mathbf{G},\mathbf{M}] \boldsymbol{\Gamma}[\rho,\mathbf{M}]^{-1}  \mathbf{C}[\rho,\mathbf{G},\mathbf{M}]^T.
\end{align}
The corresponding eigenvector gives the optimal vector for the generator $\vec{n}_{\rm opt}$, and the optimal vector for the measurement is given by $\vec{m}_{\text{opt}} = \alpha \boldsymbol{\Gamma}[\rho,\mathbf{M}]^{-1} \mathbf{C}[\rho,\mathbf{G},\mathbf{M}]^T \vec{n}_{\rm opt}$, where $\alpha$ denotes a normalization constant. 
For Eq.~\eqref{SMeq:chimax}, if we consider the measurement set $\mathbf{M}_{(k)}$ containing accessible observables up to the $k$-th order, we introduce $\chi_{(k)}^{-2}[\rho, \mathbf{G}, \mathbf{M}_{(k)}]:= \chi^{-2}_{\text{opt}}[\rho,\mathbf{G},\mathbf{M}_{(k)}]$.

\section{II.\quad Conditions for saturating the ultimate limit}

\subsection{A. The necessary and sufficient condition for pure states }

\subsubsection{1. The proof}

For a pure state $|\psi\rangle$, the necessary and sufficient condition for saturating $\chi^{-2}[|\psi\rangle, \hat{G}, \hat{M}] = F_Q [|\psi\rangle, \hat{G}] $ is ~\cite{BraunsteinPRL1994,Zhong2014,FlorianPRA2015,HofmannPRA2009}
\begin{align} \label{SMeq:T1}
\left( \hat{M} - \langle \hat{M} \rangle \right) |\psi\rangle = i c \left( \hat{G} - \langle \hat{G} \rangle \right) |\psi\rangle,
\end{align}
where $c$ is a nonzero real number and $\langle \hat{O} \rangle = \langle\psi| \hat{O} |\psi \rangle$.

\begin{proof}
We first prove Eq.~\eqref{SMeq:T1} is a sufficient condition for $\chi^{-2}[|\psi\rangle, \hat{G}, \hat{M}] = F_Q [|\psi\rangle, \hat{G}] $. Given $(\hat{M}-\langle \hat{M} \rangle) |\psi\rangle = ic (\hat{G} - \langle \hat{G} \rangle) |\psi\rangle$, we obtain the variance 
\begin{align}
\text{Var}[|\psi\rangle, \hat{M}] &= \langle \psi | \left( \hat{M} - \langle \hat{M} \rangle \right) \left( \hat{M} - \langle \hat{M} \rangle \right) |\psi\rangle \nonumber \\
&= c^2 \text{Var}[|\psi\rangle, \hat{G}],
\end{align}
and the commutator
\begin{align}
\langle [ \hat{M}, \hat{G} ]\rangle &= \langle \psi| \left[ \left( \hat{M} - \langle \hat{M} \rangle \right),  \left( \hat{G} - \langle \hat{G} \rangle \right)  \right] |\psi \rangle \nonumber \\
&= 2i \text{Im} \langle \psi| \left( \hat{M} - \langle \hat{M} \rangle \right) \left( \hat{G} - \langle \hat{G} \rangle \right) |\psi \rangle \nonumber \\
&= -2ic \text{Var}[|\psi\rangle, \hat{G}].
\end{align}
For a pure state $|\psi\rangle$, the QFI is $F_Q[|\psi\rangle,\hat{G}] = 4 \text{Var}[|\psi\rangle, \hat{G}]$. The inverse of the squeezing parameter can thus be expressed as
\begin{align}
\chi^{-2}[|\psi\rangle, \hat{G},\hat{M}] &= \frac{ |\langle [\hat{M},\hat{G}]\rangle|^2 }{\text{Var}[|\psi\rangle, \hat{M} ]} \nonumber \\
&= \frac{ 4c^2 \left( \text{Var}[|\psi\rangle, \hat{G} ] \right)^2 }{ c^2 \text{Var}[|\psi\rangle, \hat{G}] } \nonumber \\
&= 4 \text{Var}[|\psi\rangle, \hat{G}] \nonumber \\
&= F_Q[|\psi\rangle,\hat{G}].
\end{align}

Then we prove Eq.~\eqref{SMeq:T1} is a necessary condition. The inequality between $\chi^{-2}$ and $F_Q$ is
\begin{align}
\chi^{-2}[|\psi\rangle, \hat{G},\hat{M}] &= \frac{ |\langle [\hat{M},\hat{G}]\rangle|^2 }{\text{Var}[|\psi\rangle, \hat{M} ]} \nonumber \\
&= \frac{ 4 \left( \text{Im} \langle   \left( \hat{M} - \langle \hat{M} \rangle \right) \left( \hat{G} - \langle \hat{G} \rangle \right)   \rangle \right)^2 }{ \text{Var}[|\psi\rangle, \hat{M}] } \nonumber \\
& \leq \frac{ 4 \left| \langle   \left( \hat{M} - \langle \hat{M} \rangle \right) \left( \hat{G} - \langle \hat{G} \rangle \right) \rangle \right|^2 }{ \text{Var}[|\psi\rangle, \hat{M}] } \nonumber \\
& \leq 4 \text{Var}[|\psi\rangle, \hat{G}] \nonumber \\
&= F_Q[|\psi\rangle, \hat{G}].
\end{align}
Here, we use the Cauchy–Schwarz inequality $| \langle \mathbf{u},  \mathbf{v} \rangle|^2 \leq \langle \mathbf{u}, \mathbf{u} \rangle \langle \mathbf{v}, \mathbf{v} \rangle$ in the fourth line, where $\mathbf{u}=(\hat{M}-\langle \hat{M} \rangle)|\psi\rangle$ and $\mathbf{v}=(\hat{G}-\langle \hat{G} \rangle)|\psi\rangle$. Saturation requires $\mathbf{u}=\alpha \mathbf{v}$, where $\alpha$ is a complex number. Moreover, the saturation of $(\text{Im}\langle \mathbf{u}, \mathbf{v} \rangle)^2 \leq | \langle \mathbf{u},  \mathbf{v} \rangle|^2$ in the third line requires that the inner product $\langle \mathbf{u}, \mathbf{v} \rangle$ must be imaginary, yielding $\mathbf{u}=ic \mathbf{v}$, i.e., $(\hat{M}-\langle \hat{M} \rangle) |\psi\rangle = ic (\hat{G} - \langle \hat{G} \rangle) |\psi\rangle$, where $c$ is a nonzero constant. 
\end{proof}

\subsubsection{2. The geometric interpretation}

The derivative of the encoded pure state $|\psi_{\theta} \rangle=e^{-i\hat{G} \theta} |\psi\rangle$ is $|\partial_{\theta} \psi_{\theta} \rangle = -i \hat{G}|\psi_{\theta} \rangle$. It can be decomposed into a parallel component $|\partial_{\theta} \psi_{\theta} \rangle_\parallel := |\psi_{\theta} \rangle \langle \psi_{\theta} | \partial_{\theta} \psi_{\theta} \rangle$ which merely shifts the global phase, and an orthogonal component $|\partial_{\theta} \psi_{\theta} \rangle_\perp := ( \hat{I} - |\psi_{\theta} \rangle \langle \psi_{\theta} |  ) |\partial_{\theta} \psi_{\theta} \rangle$, which determines the QFI, $F_Q[|\psi_{\theta}\rangle]:=4( \langle \partial_{\theta} \psi_{\theta}| \partial_{\theta} \psi_{\theta} \rangle - |\langle \partial_{\theta} \psi_{\theta}| \psi_{\theta} \rangle |^2 ) = 4 {}_\perp\langle\partial_\theta\psi_\theta
|\partial_\theta\psi_\theta\rangle_\perp$. At $\theta=0$, the orthogonal component reads
\begin{align}
|\partial_{\theta} \psi_{\theta} \rangle_\perp |_{\theta=0} = -i  \left( \hat{G} - \langle \hat{G} \rangle \right) |\psi\rangle,
\end{align}
which is proportional to the right-hand side of Eq.~\eqref{SMeq:T1}. It indicates that, to extract the full sensitivity, the effect of the measurement on the state, $( \hat{M} - \langle \hat{M} \rangle ) |\psi\rangle$, should be fully aligned with the tangent direction of the phase variation $|\partial_{\theta} \psi_{\theta} \rangle_\perp$.
Considering the hierarchy of higher-order measurement, we introduce $\mathcal{V}_{(k)}:= \text{span}\{ (\hat{M} -\langle \hat{M} \rangle) |\psi\rangle: \hat{M} \in \mathbf{M}_{(k)} \} $. If the orthogonal component belongs to this space, $|\partial_{\theta} \psi_{\theta} \rangle_{\perp} |_{\theta=0} \in  \mathcal{V}_{(k)}$, its effect on $|\psi\rangle$ can be reproduced by $\hat{M} \in \text{span} (\mathbf{M}_{(k)})$.

\subsection{B. The necessary and sufficient condition for mixed states }

\subsubsection{1. The proof}

For a general state $\rho$, the necessary and sufficient condition for saturating $\chi^{-2}[\rho, \hat{G}, \hat{M}] = F_Q [\rho, \hat{G}] $ is ~\cite{BraunsteinPRL1994,Zhong2014,FlorianPRA2015}
\begin{align} \label{SMeq:T2}
\left( \hat{M} - \langle \hat{M} \rangle \right) \sqrt{\rho} = b \hat{L} \sqrt{\rho} ,
\end{align}
where $\hat{L}$ is the symmetric logarithmic derivative (SLD) operator and $b$ is a nonzero constant.

\begin{proof}
A state can be expressed as $\rho = \sum_\kappa q_{\kappa} |\kappa \rangle \langle \kappa |$, with $q_{\kappa}\geq 0$ and $\sum_{\kappa} q_{\kappa}=1$, so that $\sqrt{\rho} = \sum_{\kappa} \sqrt{q_{\kappa}} |\kappa \rangle \langle \kappa |$. The partial derivative of the probe $\rho_{\theta} = e^{-i\hat{G}\theta} \rho e^{i\hat{G}\theta}$ at $\theta=0$ can be expressed by the SLD operator,
\begin{align}
\partial_{\theta} \rho_{\theta} |_{\theta=0} &= \frac{1}{2}\{\rho,\hat{L}\}.
\end{align}
This leads to 
\begin{align}
\text{Tr}[\rho\hat{L}] = \partial_{\theta} \text{Tr}[\rho_{\theta}] |_{\theta=0} =0.
\end{align}
The QFI can be expressed in terms of $\hat{L}$ as
\begin{align}
F_Q[\rho,\hat{G}] = \text{Tr}[\rho \hat{L}^2].
\end{align}

We first prove that Eq.~\eqref{SMeq:T2} is a sufficient condition. The moment-based sensitivity is given by
\begin{align} \label{SMeq:errorpropagation}
\chi^{-2}[\rho, \hat{G}, \hat{M}] &= \frac{ | \partial_{\theta} \langle \hat{M} \rangle |^2_{\theta=0} }{\text{Var}[\rho, \hat{M} ]}. 
\end{align}
The denominator in Eq.~\eqref{SMeq:errorpropagation} is given by 
\begin{align}
\text{Var}[\rho, \hat{M}] &= \text{Tr}\left[ \sqrt{\rho} \left( \hat{M} -\langle \hat{M} \rangle \right) \left( \hat{M} -\langle \hat{M} \rangle \right) \sqrt{\rho}\right] \nonumber \\
&= b^2 \text{Tr}[\rho \hat{L}^2] \nonumber \\
&= b^2 F_Q[\rho, \hat{G}].
\end{align}
The numerator in Eq.~\eqref{SMeq:errorpropagation} is
\begin{align}
\partial_{\theta} \langle \hat{M} \rangle |_{\theta=0} &= \text{Tr}[\hat{M} (\partial_{\theta} \rho_{\theta} )] |_{\theta=0} \nonumber \\
&= \frac{1}{2} \text{Tr}\left[ \rho \{ \hat{L}, \hat{M} \} \right] \nonumber \\
&= \frac{1}{2} \text{Tr}\left[ \rho \{ \hat{L}, (\hat{M}-\langle \hat{M} \rangle) \} \right] \nonumber \\
&= \text{Re}\left[ \text{Tr}\left[ \rho \hat{L} (\hat{M}-\langle \hat{M} \rangle) \right] \right] \nonumber\\
&= b \text{Tr}[\rho \hat{L}^2] \nonumber \\
&= b F_Q[\rho,\hat{G}].
\end{align}
Consequently, the sensitivity in Eq.~\eqref{SMeq:errorpropagation} saturates the ultimate limit
\begin{align}
\chi^{-2}[\rho, \hat{G}, \hat{M}] &= \frac{b^2 F_Q^2[\rho,\hat{G}] }{ b^2 F_Q[\rho,\hat{G}] } \nonumber \\
&=  F_Q[\rho,\hat{G}].
\end{align}

We then prove that Eq.~\eqref{SMeq:T2} is a necessary condition. For a mixed state $\rho$, the inequality between $\chi^{-2}$ and $F_Q$ can be written as
\begin{align}\label{SMeq:T2necessary}
\chi^{-2}[\rho, \hat{G}, \hat{M}] &= \frac{ | \partial_{\theta} \langle \hat{M} \rangle |^2 |_{\theta=0} }{\text{Var}[\rho, \hat{M} ]} \nonumber \\
&= \frac{ |\frac{1}{2} \langle \{\hat{L}, \hat{M} \} \rangle_{\rho} |^2  }{\text{Var}[ \rho , \hat{M} ]} \nonumber \\
&= \frac{ ( \text{Re} \langle \hat{L} (\hat{M}-\langle \hat{M} \rangle) \rangle_{\rho} )^2 }{\text{Var}[\rho, \hat{M} ]} \nonumber \\
& \leq \frac{  | \langle \hat{L} (\hat{M}-\langle \hat{M} \rangle) \rangle_{\rho} |^2 }{\text{Var}[\rho, \hat{M} ]} \nonumber \\
& \leq \text{Tr}[\rho \hat{L}^2] \nonumber \\
&= F_Q[\rho,\hat{G}].
\end{align}
In the fifth line of Eq.~\eqref{SMeq:T2necessary}, the Cauchy–Schwarz inequality $| \langle \mathbf{u},  \mathbf{v} \rangle|^2 \leq \langle \mathbf{u}, \mathbf{u} \rangle \langle \mathbf{v}, \mathbf{v} \rangle$ is used, where $\mathbf{u}=(\hat{M}-\langle \hat{M} \rangle) \sqrt{\rho}$ and $\mathbf{v}=\hat{L}\sqrt{\rho}$ are inserted. The saturation requires $\mathbf{u}=\alpha \mathbf{v}$, with a complex number $\alpha$. Moreover, the saturation of $(\text{Re}\langle \mathbf{u}, \mathbf{v} \rangle)^2 \leq | \langle \mathbf{u},  \mathbf{v} \rangle|^2$ in the fourth line of Eq.~\eqref{SMeq:T2necessary} requires that the inner product $\langle \mathbf{u}, \mathbf{v} \rangle$ must be real, yielding $\mathbf{u}=b \mathbf{v}$, i.e., $(\hat{M}-\langle \hat{M} \rangle) \sqrt{\rho} = b \hat{L} \sqrt{\rho} $, where $b$ is a nonzero constant.

\end{proof}

\subsubsection{2. Reduce to pure-state condition}

In the specific case of pure states, $\rho=|\psi\rangle \langle \psi|$. Using $\partial_{\theta} \rho_{\theta} |_{\theta=0} = \frac{1}{2}\{\hat{L},\rho\} = -i [\hat{G},\rho]$ and $\langle \hat{L} \rangle = 0$, we obtain
\begin{align}
\frac{1}{2} \{ \hat{L}, |\psi\rangle \langle \psi| \} |\psi\rangle 
&= \frac{1}{2} \hat{L} |\psi\rangle, \\
-i [ \hat{G}, |\psi\rangle \langle \psi| ] |\psi\rangle 
&= -i \left( \hat{G}-\langle \hat{G} \rangle \right) |\psi \rangle,
\end{align}
which yields
\begin{align}
\hat{L} |\psi\rangle = -2i \left( \hat{G}-\langle \hat{G} \rangle \right) |\psi \rangle.
\end{align}
Consequently, the mixed-state saturation condition in Eq.~\eqref{SMeq:T2} reduces to the pure-state condition in Eq.~\eqref{SMeq:T1} with $c=-2b$.

\subsubsection{3. The geometric interpretation}

For $\rho= \sum_{\kappa} q_{\kappa} |\kappa \rangle \langle \kappa|$, the projectors onto its support and orthogonal complement are $\hat{\Pi} = \sum_{\kappa: q_{\kappa}>0} |\kappa \rangle \langle \kappa|$ and $\hat{\Pi}^{\perp} = \hat{I} - \hat{\Pi}$, respectively. The SLD operator can be expressed as
\begin{align}
\hat{L} &= \left( \begin{matrix}
    \hat{L}_{\rm ss} & \hat{L}_{\rm so}  \\
    \hat{L}_{\rm os} & \hat{L}_{\rm oo}
\end{matrix} \right) = \left( \begin{matrix}
    \hat{\Pi} \hat{L} \hat{\Pi} & \hat{\Pi} \hat{L} \hat{\Pi}^{\perp} \\
    \hat{\Pi}^{\perp} \hat{L} \hat{\Pi} & \hat{\Pi}^{\perp} \hat{L} \hat{\Pi}^{\perp}
\end{matrix} \right).
\end{align}
We first show that
\begin{align} \label{SMeq: notfullrank2}
\hat{M} - \langle \hat{M} \rangle  = b \left( \begin{matrix}
    \hat{L}_{\rm ss} & \hat{L}_{\rm so}  \\
    \hat{L}_{\rm os} & \hat{A}
\end{matrix} \right),
\end{align}
where $\hat{A}$ is an arbitrary Hermitian block, satisfies Eq.~\eqref{SMeq:T2}. Introducing $\rho_{\rm s} = \sum_{\kappa: q_{\kappa}>0} q_{\kappa} |\kappa\rangle \langle \kappa|$, we can calculate the left- and right-hand sides of Eq.~\eqref{SMeq:T2} as
\begin{align}
\left( \hat{M} -\langle \hat{M} \rangle \right) \sqrt{\rho} &= b \left( \begin{matrix}
    \hat{L}_{\rm ss} & \hat{L}_{\rm so}  \\
    \hat{L}_{\rm os} & \hat{A}
\end{matrix} \right) 
\left( \begin{matrix}
    \sqrt{\rho_{\rm s}} & 0  \\
    0 & 0
\end{matrix} \right) = b \left( \begin{matrix}
    \hat{L}_{\rm ss} \sqrt{\rho_{\rm s}} & 0  \\
    \hat{L}_{\rm os} \sqrt{\rho_{\rm s}} & 0
\end{matrix} \right), \\
b \hat{L} \sqrt{\rho} &= b \left( \begin{matrix}
    \hat{L}_{\rm ss} & \hat{L}_{\rm so}  \\
    \hat{L}_{\rm os} & \hat{L}_{\rm oo}
\end{matrix} \right) 
\left( \begin{matrix}
    \sqrt{\rho_{\rm s}} & 0  \\
    0 & 0
\end{matrix} \right) = b \left( \begin{matrix}
    \hat{L}_{\rm ss} \sqrt{\rho_{\rm s}} & 0  \\
    \hat{L}_{\rm os} \sqrt{\rho_{\rm s}} & 0
\end{matrix} \right),
\end{align}
leading to Eq.~\eqref{SMeq:T2}, $\left( \hat{M} -\langle \hat{M} \rangle \right) \sqrt{\rho} = b \hat{L} \sqrt{\rho}$. 
This indicates that the choice of $\hat{A}$ does not affect the saturation condition.
When $\rho$ is full-rank, i.e., $\hat{\Pi}^{\perp} = \emptyset$, Eq.~\eqref{SMeq: notfullrank2} becomes 
\begin{align} \label{eq: fullrank2}
 \hat{M} - \langle \hat{M} \rangle   = b \hat{L}.
\end{align}

Conversely, based on Eq.~\eqref{SMeq:T2} and $\sqrt{\rho}|\kappa\rangle=\sqrt{q_{\kappa}}|\kappa\rangle$, we have
\begin{align} \label{SMeq:T2kappa}
\left( \hat{M} -\langle \hat{M}  \rangle - b \hat{L} \right) |\kappa\rangle = 0.
\end{align}
In finite-dimensional Hilbert space, it gives
\begin{align} \label{SMeq:T2Pi}
\left( \hat{M} -\langle \hat{M}  \rangle - b \hat{L} \right) \hat{\Pi} = 0.
\end{align}
Therefore, it sets the constraints on three blocks
\begin{align}
\hat{\Pi} \left( \hat{M} -\langle \hat{M}  \rangle - b \hat{L} \right) \hat{\Pi} &= 0 , \\
\hat{\Pi}^{\perp} \left( \hat{M} -\langle \hat{M}  \rangle - b \hat{L} \right) \hat{\Pi} &= 0 ,\\
\hat{\Pi} \left( \hat{M} -\langle \hat{M}  \rangle - b \hat{L} \right) \hat{\Pi}^{\perp} &= \left( \hat{\Pi}^{\perp} \left( \hat{M} -\langle \hat{M}  \rangle - b \hat{L} \right) \hat{\Pi} \right)^{\dagger} =0.
\end{align}
Here, we use $\hat{M}=\hat{M}^\dagger$ and $\hat{L}=\hat{L}^\dagger$. These results yield Eq.~\eqref{SMeq: notfullrank2}. 

In a finite-dimensional Hilbert space, Eq.~\eqref{SMeq: notfullrank2} is a necessary and sufficient condition for Eq.~\eqref{SMeq:T2}. However, in the case of an infinite-dimensional space, the derivation from Eq.~\eqref{SMeq:T2kappa} to Eq.~\eqref{SMeq:T2Pi} does not always hold if $( \hat{M} -\langle \hat{M}  \rangle - b \hat{L} )$ is an unbounded operator, so the necessity is not always guaranteed.

Based on these properties, we now characterize the geometry of the metrological rank. Since the rescaling or a constant shift on the measurement does not affect the sensitivity $\chi^{-2}$, the optimal measurement can be reexpressed by $\hat{M}' = (\hat{M}-\langle \hat{M} \rangle)/b$. To modify the given $\hat{L}$, we now introduce a Hermitian operator, $\hat{A}':= \hat{M}'-\hat{L}$, which can be expressed in the block form as
\begin{align}
\hat{A}' &= \left( \begin{matrix}
    0 & 0 \\
    0 & \hat{A}- \hat{L}_{\rm oo}
\end{matrix} \right).
\end{align}
$\hat{A}'$ acts only within the orthogonal complement $\hat{\Pi}^{\perp}$ so that $\hat{A}'\sqrt{\rho}=0$.
The set of optimal observables can be defined by $\mathbf{O}:= \{ \hat{L}+\hat{A}': \hat{A}'=\hat{A}'^{\dagger}, \hat{A}'\sqrt{\rho}=0 \}$.
Therefore, an optimal measurement of $k$-th order $\hat{M}' \in \text{span} (\mathbf{M}_{(k)} \cup \{\hat{I}\} ) $ exists, if the intersection between two sets satisfies $\text{span} (\mathbf{M}_{(k)} \cup \{\hat{I}\} ) \cap \mathbf{O}  \neq \emptyset$, where $\hat{I}$ is included since a constant shift has no effect on the sensitivity or the measurement order. Modifying the SLD operator within the orthogonal complement space by $\hat{A}'$ may allow an optimal observable of lower order. For a given generator, the metrological rank corresponds to the minimum complexity among all optimal observables,
\begin{align}
\tilde{k}^{\star}(\rho,\hat{G}) = \min\{k: \text{span} (\mathbf{M}_{(k)} \cup \{\hat{I}\}) \cap \mathbf{O}  \neq \emptyset \}.
\end{align}
%

\section{III.\quad Displacement sensing in continuous-variable systems}

\subsection{A. Pure CV states}

\subsubsection{1. Pure Gaussian states}

A pure Gaussian state can be prepared from the vacuum $|0\rangle$ by a Gaussian unitary,
\begin{align}
|\psi_{\rm G} \rangle = \hat{U}_{\rm G} |0\rangle,
\end{align}
where 
\begin{align}
\hat{U}_{\rm G} = \hat{D}(\alpha) \hat{S}(\zeta).
\end{align}
Here, $\hat{D}(\alpha)=\exp{\left( \alpha \hat{a}^\dagger - \alpha^* \hat{a} \right)}$ is the displacement operator, and $\hat{S}(\zeta) = \exp{\left( \frac{1}{2} \left( \zeta^* \hat{a}^2 - \zeta \hat{a}^{\dagger 2} \right) \right)}$ is the squeezing operator with the squeezing parameter $\zeta = s e^{i\vartheta}$. 

First, we prove the sufficient condition: For any pure Gaussian states in CV displacement sensing, the metrological rank is $k^{\star}(|\psi_{\rm G}\rangle) =1$. 
We start with the vacuum state $|0\rangle$. 
A linear generator can be expressed by $\hat{G} = \vec{n} \cdot \mathbf{G} = \cos{(\theta_{\vec{n}} )} \hat{x} + \sin{(\theta_{\vec{n}} )} \hat{p}$, with the detection angle $\theta_{\vec{n}}$.
The linear measurement can be written as $\hat{M}= \tilde{m}_x \hat{x} +  \tilde{m}_p \hat{p}$. 
Since $\langle 0| \hat{x}|0\rangle = \langle 0| \hat{p}|0\rangle=0$, the pure-state saturation condition becomes $\hat{M}|0\rangle = ic \hat{G}|0\rangle$, yielding
\begin{align}
\frac{ \tilde{m}_x + i \tilde{m}_p }{\sqrt{2}} |1\rangle = i c \frac{\cos{(\theta_{\vec{n}})} + i \sin{(\theta_{\vec{n}})} }{\sqrt{2}} |1\rangle.
\end{align}
Considering the normalization of $\vec{m}$, we obtain the optimal measurement $\hat{M}_{\rm opt} = -\sin{(\theta_{\vec{n}})} \hat{x} + \cos{(\theta_{\vec{n}} )} \hat{p} $, whose direction is orthogonal to that of the phase generator, $\vec{n}^T \cdot \vec{m}=0$. Therefore, we show that for any linear generator $\hat{G}$, 
\begin{align}
\tilde{k}^{\star}(|0\rangle, \hat{G}) =1.
\end{align}
Then we extend this result from the vacuum states to pure Gaussian states. For any linear generator $\hat{G}\in \text{span}\{\hat{x}, \hat{p}\}$ and any state $\rho$, the property of Gaussian unitaries,
\begin{align}
\tilde{k}^{\star}( \hat{U}_{\rm G}\rho  \hat{U}_{\rm G}^\dagger, \hat{G}) = \tilde{k}^{\star}(\rho, \hat{U}_{\rm G}^\dagger \hat{G} \hat{U}_{\rm G}),
\end{align}
naturally yields 
\begin{align}\label{SMeq:UGbound}
\tilde{k}^{\star}( \hat{U}_{\rm G}\rho  \hat{U}_{\rm G}^\dagger, \hat{G}) \leq \max\{ \tilde{k}^{\star}(\rho, \hat{x} ), \tilde{k}^{\star}(\rho, \hat{p} ) \}.
\end{align}
Since $\tilde{k}^{\star}(|0\rangle, \hat{G}) =1$ holds for any linear generator and $k^{\star}\geq 1$, we thus obtain 
\begin{align}
k^{\star}(|\psi_{\rm G} \rangle, \mathbf{G}) = 1.
\end{align}

We then prove the necessary condition: If a pure state has $k^{\star}(|\psi\rangle)=1$ in CV displacement sensing, it must be a pure Gaussian state $|\psi\rangle = |\psi_{\rm G} \rangle$. For $\mathbf{G}=\{\hat{x}, \hat{p}\}$, the covariance matrix is
\begin{align}
\boldsymbol{\Gamma} [|\psi\rangle, \mathbf{G}] =  \left( \begin{matrix}
    \text{Var}(\hat{x}) & \text{Cov}(\hat{x},\hat{p}) \\
    \text{Cov}(\hat{p},\hat{x}) & \text{Var}(\hat{p})
\end{matrix}   \right).
\end{align}
We denote its maximum and minimum eigenvalues by $\{ \lambda_{+}, \lambda_{-}\}$, and denote the corresponding eigenvectors by $\{ \vec{e}_{+}, \vec{e}_{-} \}$, respectively. Therefore, the maximum QFI is $F_Q[|\psi\rangle, \mathbf{G}]= 4 \lambda_{+}$, and the optimal phase generator is $\hat{G}_{\rm opt}=\vec{e}_{+} \cdot \mathbf{G} = \left( \cos{\theta_{\vec{n}}^{\rm opt}} \hat{x} + \sin{\theta_{\vec{n}}^{\rm opt}} \hat{p}  \right)$. We now introduce a rotated coordinate system with $\hat{R}=e^{-i\theta_{\vec{n}}^{\rm opt} \hat{n}}$, based on two orthogonal eigenvectors $\{ \vec{e}_{+}, \vec{e}_{-} \}$,
\begin{align}
\hat{x}' &:= \vec{e}_{+} \cdot \mathbf{G} = \hat{G}_{\rm opt}= \hat{R}^\dagger \hat{x} \hat{R} , \\
\hat{p}' &:= \vec{e}_{-} \cdot \mathbf{G} =\hat{R}^\dagger \hat{p} \hat{R},
\end{align}
which satisfies $[\hat{x}',\hat{p}']=i$.
The pure-state saturation condition is 
\begin{align}\label{SMeq:Saturationxp}
( \hat{M} - \langle \hat{M} \rangle) |\psi \rangle = i c (\hat{x}'-\langle \hat{x}' \rangle ) |\psi\rangle,
\end{align}
which yields the covariance 
\begin{align}\label{SMeq:Covxp1}
\text{Cov}(\hat{M}, \hat{x}') &= \text{Cov}\left( ( \hat{M} - \langle \hat{M} \rangle)  , (\hat{x}'-\langle \hat{x}' \rangle ) \right) \nonumber \\
&= \text{Re} \langle \psi| ( \hat{M} - \langle \hat{M} \rangle)  (\hat{x}'-\langle \hat{x}' \rangle ) |\psi \rangle \nonumber \\
&= \text{Re}[-ic \text{Var}[\hat{x}'] ] \nonumber \\
& = 0.
\end{align}
By expressing the measurement $\hat{M}$ in terms of new basis $\{\hat{x}', \hat{p}'\}$,
\begin{align}
\hat{M} = \tilde{m}_{x'} \hat{x}' + \tilde{m}_{p'} \hat{p}',
\end{align}
we obtain
\begin{align}\label{SMeq:Covxp2}
\text{Cov}(\hat{M}, \hat{x}') &= \tilde{m}_{x'} \text{Var}[\hat{x}'] + \tilde{m}_{p'} \text{Cov}(\hat{p}', \hat{x}') \nonumber \\
&= \tilde{m}_{x'} \text{Var}[\hat{x}']. 
\end{align}
Combining Eq.~\eqref{SMeq:Covxp1} and Eq.~\eqref{SMeq:Covxp2}, we find that $\tilde{m}_{x'}=0$, i.e., the optimal linear measurement satisfying Eq.~\eqref{SMeq:Saturationxp} is $\hat{M} = \hat{p}'$, whose direction must be orthogonal to that of the generator. 
Eq.~\eqref{SMeq:Saturationxp} thus becomes
\begin{align}\label{SMeq:Saturationxp2}
( \hat{p}' - \langle \hat{p}' \rangle) |\psi \rangle = i c (\hat{x}'-\langle \hat{x}' \rangle ) |\psi\rangle,
\end{align}
where $\langle [\hat{p}', \hat{x}'] \rangle = -2i c \text{Var}[\hat{x}']=-i$ yields $c>0$.
In the $x'$ representation, Eq.~\eqref{SMeq:Saturationxp2} can be rewritten as 
\begin{align}
\left( - i \frac{d}{d x'} - p'_0 \right) \psi(x') = ic (x' - x'_0 ) \psi(x'),
\end{align}
whose solution is
\begin{align} \label{SMeq: pureGx'}
\psi(x') = \left( \frac{c}{\pi} \right)^{1/4} \exp{\left[ - \frac{c}{2} (x'-x'_0)^2 + i p'_0 x' \right]},
\end{align}
where $x'_0= \langle \psi|\hat{x}'|\psi\rangle$, $p'_0 = \langle \psi|\hat{p}'|\psi\rangle$. This is a Gaussian wave function in the rotation representation. Since the rotation $\hat{R}$ is also a Gaussian unitary, the original state must also be a pure Gaussian state,  $|\psi\rangle= |\psi_{\rm G} \rangle$.

In conclusion, we prove that a pure Gaussian state is the necessary and sufficient condition for $k^{\star}(|\psi\rangle, \mathbf{G})=1$ in CV displacement sensing.

\subsubsection{2. Pure states of finite stellar rank}
A pure state of a finite stellar rank $r$ can be expressed as
\begin{align}\label{SMeq:psir}
|\psi_r \rangle = \hat{U}_{\rm G} \sum_{m=0}^r c_m |m\rangle,
\end{align}
where $\sum_{m=0}^r |c_m|^2=1$ and $c_r\neq 0$.
In this section, we prove that a pure state with a finite stellar rank also has a bounded metrological rank.

We start by considering its core state
\begin{align}\label{SMeq:psic}
|\psi_{\rm c} \rangle &= \sum_{m=0}^r c_m |m\rangle,
\end{align}
where $|\psi_{\rm c}\rangle \in \mathcal{H}_r = \text{span}\{|0\rangle, \cdots, |r\rangle \}$.
We choose the SLD operator as
\begin{align}
\hat{L} = -2i [\hat{G}, |\psi_{\rm c} \rangle \langle \psi_{\rm c} | ] .
\end{align}
Since $\hat{G}$ is a linear combination of $\hat{a}$ and $\hat{a}^\dagger$,  the support of $\hat{L}$ is in $\mathcal{H}_{r+1} = \text{span}\{|0\rangle, \cdots, |r+1\rangle\}$.
$\hat{L}$ has the expectation value $\langle \hat{L} \rangle = 0$, and its effect on $|\psi_{\rm c}\rangle$ is
\begin{align}
\hat{L} |\psi_{\rm c} \rangle &= -2i\left( \hat{G} - \langle \hat{G} \rangle \right) |\psi_{\rm c} \rangle.
\end{align}

According to the geometric interpretation of the saturation condition, it suffices to construct a Hermitian operator that reproduces the action of the SLD on $|\psi_{\rm c} \rangle$. Therefore, we construct a Hermitian measurement $\hat{M}$, which can be expressed as finite polynomial of $\{\hat{a}, \hat{a}^\dagger\}$, such that
\begin{align} \label{SMeq:XmTm}
\hat{M} |m\rangle = \hat{L}|m\rangle,
\end{align}
for all $m=0,\cdots,r$.
This requires $\hat{M}$ to reproduce the action of $\hat{L}$ on each state $|m\rangle$ in $\mathcal{H}_r$, so that $\hat{M}$ can also satisfy the saturation condition, $( \hat{M} - \langle \hat{M} \rangle ) |\psi_{\rm c} \rangle = ic ( \hat{G} - \langle \hat{G} \rangle ) |\psi_{\rm c} \rangle$. 
Therefore, we construct a Hermitian operator $\hat{M}$ of the form
\begin{align}\label{SMeq:Mpolynomial}
\hat{M} &= f_0 (\hat{n}) + \sum_{q=1}^{r+1} \left[ \hat{a}^{\dagger q} f_q(\hat{n}) + \left( f_q(\hat{n}) \right)^\dagger \hat{a}^q \right],
\end{align}
where $f_q(z) = \sum_{j=0}^R u_{qj} z^j$ is a polynomial of finite degree at most $R$, with complex coefficients $u_{qj}$ for $q\neq 0$ and real coefficients $u_{0j}$ for $q=0$. Here, $q$ denotes the change in photon number.

The operator $\hat{a}^{\dagger q} f_q(\hat{n})$ increases the photon number of $|m\rangle$ by $q$, yielding
\begin{align}
\hat{a}^{\dagger q} f_q(\hat{n}) |m\rangle = f_q (m) \sqrt{ \frac{(m+q)!}{m!} } |m+q \rangle.
\end{align}
Eq.~\eqref{SMeq:XmTm} gives
\begin{align}
\langle m+q | \hat{M} | m\rangle = \langle m+q | \hat{L} | m\rangle = L_{m+q,m},
\end{align}
where $L_{m+q,m}$ is the matrix element of $\hat{L}$. 
So we obtain
\begin{align} \label{SMeq:fqm}
f_q(m) &= L_{m+q,m} \sqrt{ \frac{m!}{(m+q)!} }.
\end{align}
Note that since the support of $\hat{L}$ is contained in $\mathcal{H}_{r+1}$, $L_{m+q,m}=0$ for $m+q>r+1$. For $0 \leq m \leq r$, this directly leads to the values $f_q(m)=0$ if $m+q>r+1$.

For $m=0,\cdots,r$, a set of $r+1$ data points $\big\{ (0, f_q(0) ), \cdots, (r, f_q(r) ) \big\}$ is given by Eq.~\eqref{SMeq:fqm}. 
To construct the polynomial $f_q(z)$ from these points, we use the method of Lagrange interpolation.
For $r+1$ data pairs, there exists a unique Lagrange interpolating polynomial of degree at most $r$, which is given by
\begin{align}\label{SMeq:fqz}
f_q(z) = \sum_{m=0}^r L_{m+q,m} \sqrt{ \frac{m!}{(m+q)!} } \ell_m(z),
\end{align}
where the Lagrange basis polynomials are defined as
\begin{align}
\ell_m (z) &= \prod_{j=0 (j\neq m)}^r \frac{(z-j)}{(m-j)} .
\end{align}
Similarly, for $q=0$, $f_0(z) = \sum_{m=0}^r L_{mm} \ell_m(z)$.

We then show that the same Lagrange polynomial $f_q(z)$ naturally matches the term $f_q(\hat{n})^{\dagger} \hat{a}^q$ in Eq.\eqref{SMeq:Mpolynomial}. For $m\geq q$, this operator acts on $|m\rangle$ as
\begin{align}
f_q(\hat{n})^\dagger \hat{a}^q |m\rangle &= \sqrt{ \frac{m!}{ (m-q)! } } f_q (m-q)^* |m-q \rangle. 
\end{align}
The condition $\langle m-q| \hat{M} |m\rangle = L_{m-q,m}$ yields
\begin{align}
f_q(m-q)^* = L_{m-q,m} \sqrt{ \frac{(m-q)!}{m!} }.
\end{align}
Using $L_{m-q,m}^* = L_{m,m-q}$, we obtain
\begin{align}
f_q(m-q) = L_{m,m-q} \sqrt{ \frac{(m-q)!}{m!} }.
\end{align}
It takes the same form as Eq.~\eqref{SMeq:fqm} by relabeling $m'=m-q$.
Therefore, the polynomial Eq.~\eqref{SMeq:fqz} constructed from the raising term $\hat{a}^{\dagger q} f_q(\hat{n})$ also matches the lowering term $( f_q(\hat{n}) )^\dagger \hat{a}^q$.

In this way, we prove that the constructed operator $\hat{M}$ in Eq.~\eqref{SMeq:Mpolynomial} satisfies 
Eq.~\eqref{SMeq:XmTm} for all $m=0,\ldots,r$. Since $\langle \psi_{\rm c}| \hat{M} |\psi_{\rm c} \rangle =0$, we obtain the pure-state saturation 
condition with $c=-2$.

Finally, we identify the maximum order of $\hat{M}$ in $\hat{x}$ and $\hat{p}$. Since the degree of $f_q(z)$ is at most $r$ and the measurement order of $\hat{n}$ is $2$, the measurement order of $f_q(\hat{n})$ is at most $2r$. 
The raising and lowering operators $(\hat{a}^{\dagger})^{q}$ and $\hat{a}^{q}$ contribute at most $r+1$ to the polynomial degree.
Consequently, the measurement order of $\hat{M}$ is upper bounded by $3r+1$. 
Since this result holds for any linear generator, we obtain the upper bound on the metrological rank of any core state in Eq.~\eqref{SMeq:psic},
\begin{align}
k^* (|\psi_{\rm c} \rangle, \mathbf{G} ) \leq 3r+1.
\end{align}
According to Eq.~\eqref{SMeq:UGbound}, this bound can be directly extended to any pure state with finite stellar rank $r$ in Eq.~\eqref{SMeq:psir}, 
\begin{align}
k^* (|\psi_r \rangle, \mathbf{G} ) \leq 3r+1.
\end{align}
%

\subsubsection{3. States generated by higher-order quadrature interactions}

A pure state generated by the $d$-th-order quadrature interaction is
\begin{align}
|\psi_d\rangle &= e^{i g \hat{x}^d} |0\rangle,
\end{align}
with the integer $d\geq 3$ and the real constant $g>0$. Its wave function is
\begin{align}
\psi_d(x) &= \pi^{-\frac{1}{4}} \exp\left( - \frac{x^2}{2} + i g x^d \right),
\end{align}
which enables the analytical expressions for any expectations $\langle \psi_d| \hat{x}^a \hat{p}^b |\psi_d \rangle$ with non-negative integers $a,b$. For example, for the first-order moments, we have $\langle \hat{x} \rangle=0$ and $\langle \hat{p} \rangle = d g m_{d-1}$.

For $\mathbf{G}=\{\hat{x},\hat{p}\}$, its covariance matrix is
\begin{align}
\boldsymbol{\Gamma}[|\psi_d\rangle, \mathbf{G}] &= \left( \begin{matrix}
    \text{Var}[\hat{x}] & \text{Cov}(\hat{x},\hat{p}) \\
    \text{Cov}(\hat{x},\hat{p}) & \text{Var}[\hat{p}]
\end{matrix} \right) 
= \left( \begin{matrix}
    \frac{1}{2} & d g m_{d} \\
    d g m_{d} & \frac{1}{2}+ d^2 g^2 \left( m_{2d-2} - m_{d-1}^2 \right),
\end{matrix} \right)
\end{align}
where $m_j:=\langle 0|\hat{x}^j|0\rangle$. For $j=0$, $m_0=1$; for the even number $j=2l$, $m_{2l}= \frac{(2l-1)!!}{2^l}$; and for the odd number $j=2l+1$, $m_{2l+1}=0$.
The maximum QFI is,
\begin{align} \label{SMeq: QFIpsid}
F_Q(|\psi_d\rangle, \mathbf{G}) = 2 + 2 d^2 g^2 \left( m_{2d-2} - m_{d-1}^2 \right) + 2\sqrt{ d^4 g^4 \left( m_{2d-2} - m_{d-1}^2 \right)^2 + 4  d^2 g^2 m_d^2 }.
\end{align}
The optimal phase generator can be expressed by $\hat{G}_{\rm opt} = \sin{\theta_{\vec{n}}^{\rm opt} } \hat{x} + \cos{\theta_{\vec{n}}^{\rm opt} } \hat{p} $, with the angle
\begin{align} \label{SMeq: Goptpsid}
\theta_{\vec{n}}^{\rm opt} = \frac{1}{2} \arctan\left[ \frac{2m_d}{d g \left( m_{2d-2} - m_{d-1}^2 \right)} \right].
\end{align}
When $d$ is an odd number, $m_d=0$, which yields the maximum QFI $F_Q(|\psi_{d=\text{odd}}\rangle, \mathbf{G})= 2 + \frac{ 4d^2 g^2 }{ 2^{d-1} } \left[ (2d-3)!! - \left( (d-2)!! \right)^2 \right]$, and the corresponding optimal generator $\hat{G}_{\rm opt} = \hat{p}$.

The pure-state saturation condition for $|\psi_d\rangle$ is
\begin{align}\label{SMeq:SarturationPsid}
\left( \hat{M} - \langle \hat{M} \rangle \right)|\psi_d \rangle = i  \left( \hat{G} - \langle \hat{G} \rangle \right)|\psi_d \rangle,
\end{align}
where we set $c=1$ without loss of generality. We first consider $\hat{G} = \hat{x}$. The right-hand side of Eq.~\eqref{SMeq:SarturationPsid} is
\begin{align} \label{SMeq: RightSaturationX}
i \left( \hat{x} - \langle \hat{x} \rangle \right) |\psi_d\rangle = i \hat{x} |\psi_d\rangle.
\end{align}
Then we want to construct a measurement $\hat{M}_x$ that yields the same expression. To yield the imaginary term in Eq.~\eqref{SMeq: RightSaturationX}, we consider the effect of $\hat{p}$ on $|\psi_d\rangle$,
\begin{align} \label{SMeq: ppsid}
\hat{p}|\psi_d\rangle = \left( d g \hat{x}^{d-1} + i \hat{x} \right) |\psi_d\rangle.
\end{align}
Comparing Eq.~\eqref{SMeq: RightSaturationX} with Eq.~\eqref{SMeq: ppsid}, we thus construct
\begin{align} \label{SMeq: psidMx}
\hat{M}_x &= \hat{p} - d g \hat{x}^{d-1},
\end{align}
so that it satisfies Eq.~\eqref{SMeq:SarturationPsid}
\begin{align}
(\hat{M}_x - \langle \hat{M}_x \rangle ) |\psi_d\rangle &= \left( \hat{p} - d g \hat{x}^{d-1} \right) |\psi_d \rangle - \langle \psi_d | \left( \hat{p} - d g \hat{x}^{d-1} \right) |\psi_d \rangle |\psi_d \rangle \nonumber \\
&= i \hat{x} |\psi_d \rangle - \left( d g m_{d-1} - d g m_{d-1}  \right) |\psi_d \rangle \nonumber \\
&= i \hat{x} |\psi_d \rangle.
\end{align}
Eq.~\eqref{SMeq: psidMx} shows that the rank for $\hat{G}=\hat{x}$ is upper bounded,
\begin{align}
\tilde{k}^{\star} (|\psi_d\rangle, \hat{x}) \leq d-1.
\end{align}

Then, we consider $\hat{G}=\hat{p}$, the right-hand side of Eq.~\eqref{SMeq:SarturationPsid} is
\begin{align} \label{SMeq: RightSaturationP}
i \left( \hat{p} - \langle \hat{p} \rangle \right) |\psi_d\rangle = \left( - \hat{x} + i d g (\hat{x}^{d-1} -m_{d-1} ) \right) |\psi_d\rangle.
\end{align}
Analogously, to yield the imaginary term in Eq.~\eqref{SMeq: RightSaturationP}, we introduce $\hat{p}$ to construct a Hermitian operator
\begin{align}
\mathcal{S}\left( f(\hat{x}) \hat{p} \right) = \frac{\left( f(\hat{x}) \hat{p} + \hat{p} f(\hat{x}) \right)}{2},
\end{align}
where $f(\hat{x})$ is a polynomial of $\hat{x}$. Acting on $|\psi_d\rangle$, it gives
\begin{align} \label{SMeq: Sfxppsid}
\mathcal{S}\left( f(\hat{x}) \hat{p} \right) |\psi_d\rangle = \left[ d g \hat{x}^{d-1} f(\hat{x}) + i \left( \hat{x} f(\hat{x}) - \frac{1}{2} f'(\hat{x}) \right)  \right]|\psi_d \rangle.
\end{align}
Comparing the imaginary terms in Eq.~\eqref{SMeq: RightSaturationP} and Eq.~\eqref{SMeq: Sfxppsid}, we obtain the equality for $f(\hat{x})$
\begin{align}
\hat{x} f(\hat{x}) - \frac{1}{2} f'(\hat{x}) = \hat{x}^{d-1} -m_{d-1}.
\end{align}
It can be solved as
\begin{align}
f(\hat{x}) = \sum_{l=0}^{ \lfloor (d-2)/2 \rfloor } \frac{ (d-2)!! }{2^l (d-2-2l)!!} \hat{x}^{d-2-2l} ,
\end{align}
which is a polynomial of degree $d-2$. By comparing the real parts in both Eq.~\eqref{SMeq: RightSaturationP} and Eq.~\eqref{SMeq: Sfxppsid}, we then construct the measurement
\begin{align}\label{SMeq: psidMp}
\hat{M}_p = d g \mathcal{S}(f(\hat{x}) \hat{p}) - d^2 g^2 \hat{x}^{d-1} f(\hat{x}) - \hat{x}.
\end{align}
Acting on $|\psi_d\rangle$, it reads
\begin{align}
\hat{M}_p |\psi_d\rangle &= \left[ d g \mathcal{S}(f(\hat{x}) \hat{p}) - d^2 g^2 \hat{x}^{d-1} f(\hat{x}) - \hat{x} \right] |\psi_d \rangle \nonumber \\
&= \left[ d g \left( d g \hat{x}^{d-1} f(\hat{x}) + i \left( \hat{x} f(\hat{x}) - \frac{1}{2} f'(\hat{x}) \right)  \right) - d^2 g^2 \hat{x}^{d-1} f(\hat{x}) - \hat{x} \right] |\psi_d \rangle \nonumber \\
&= \left[ i d g \left( \hat{x}^{d-1} -m_{d-1} \right)    - \hat{x} \right] |\psi_d \rangle \nonumber \\
&= i \left( \hat{p} - \langle \hat{p} \rangle \right) |\psi_d \rangle.
\end{align}
This implies $\langle \hat{M}_p\rangle= i (\langle \hat{p} \rangle - \langle \hat{p} \rangle) =0$. Therefore, $\hat{M}_p$ in Eq.~\eqref{SMeq: psidMp} satisfies Eq.~\eqref{SMeq:SarturationPsid}, indicating that the rank for $\hat{G}=\hat{p}$ is upper bounded,
\begin{align}
\tilde{k}^{\star} (|\psi_d\rangle, \hat{p}) \leq 2d-3.
\end{align}

Therefore, for the optimal generator $\hat{G}_{\rm opt} = \sin( \theta_{\vec{n}}^{\rm opt} ) \hat{x} + \cos(\theta_{\vec{n}}^{\rm opt} ) \hat{p}$, where $\cos(\theta_{\vec{n}}^{\rm opt} ) \neq 0$ since $\text{Var}[|\psi_d\rangle, \hat{p}] > \text{Var}[|\psi_d\rangle, \hat{x}]$, the corresponding optimal measurement can be constructed as
\begin{align}
\hat{M}_{\rm opt} =  \sin( \theta_{\vec{n}}^{\rm opt} ) \hat{M}_x + \cos(\theta_{\vec{n}}^{\rm opt} ) \hat{M}_p, 
\end{align}
so that it naturally satisfies Eq.~\eqref{SMeq:SarturationPsid},
\begin{align}
\left( \hat{M}_{\rm opt} - \langle \hat{M}_{\rm opt} \rangle \right)|\psi_d \rangle &= \sin( \theta_{\vec{n}}^{\rm opt} ) \left(  \hat{M}_x -\langle \hat{M}_x \rangle \right) |\psi_d \rangle + \cos(\theta_{\vec{n}}^{\rm opt} ) \left(  \hat{M}_p -\langle \hat{M}_p \rangle \right) |\psi_d \rangle \nonumber \\
&= i \sin( \theta_{\vec{n}}^{\rm opt} )\left( \hat{x} -\langle \hat{x} \rangle \right) |\psi_d \rangle + i \cos(\theta_{\vec{n}}^{\rm opt} ) \left(  \hat{p} -\langle \hat{p} \rangle \right) |\psi_d \rangle \nonumber \\
&= i \left(  \hat{G}_{\rm opt} -\langle \hat{G}_{\rm opt} \rangle \right) |\psi_d \rangle.
\end{align}
It implies that the metrological rank of $|\psi_d\rangle$ for the optimal generator is upper bounded by 
\begin{align}\label{Smeq: kpsidupper}
k^{\star} (|\psi_d\rangle, \mathbf{G} ) \leq 2d-3.
\end{align}

After constructing the upper bound in Eq.~\eqref{Smeq: kpsidupper}, we now prove that this inequality is saturated. Suppose that there exists a measurement operator $\hat{M}'$, that is a polynomial of $\{ \hat{x}, \hat{p}\}$ of degree at most $2d-4$ and also satisfies Eq.~\eqref{SMeq:SarturationPsid} for $\hat{G}_{\rm opt}$. We can then define a Hermitian operator
\begin{align}
\hat{A} := \left( \hat{M}_{\rm opt} - \langle \hat{M}_{\rm opt} \rangle \right) - \left( \hat{M}' - \langle \hat{M}' \rangle \right),
\end{align}
which is obviously a polynomial of degree $2d-3$. It satisfies
\begin{align}
\hat{A} |\psi_d \rangle &= i \left( \hat{G}_{\rm opt} - \langle \hat{G}_{\rm opt} \rangle \right) |\psi_d \rangle -  i \left( \hat{G}_{\rm opt} - \langle \hat{G}_{\rm opt} \rangle \right) |\psi_d \rangle =0.
\end{align}
We prove in the following that such operator does not exist.

For $\hat{U}_d = e^{i g \hat{x}^d}$, we introduce a Hermitian operator
\begin{align}\label{SMeq:B}
\hat{B} = \hat{U}_d^\dagger \hat{A} \hat{U}_d.
\end{align}
Since $\hat{U}_d^\dagger \hat{x} \hat{U}_d = \hat{x}$ and $\hat{U}_d^\dagger \hat{p} \hat{U}_d = \hat{p} + d g \hat{x}^{d-1}$, $\hat{B}$ is still a finite polynomial of $\{\hat{x},\hat{p}\}$. Therefore, it can be reexpressed in terms of $\{\hat{a}, \hat{a}^\dagger \}$,
\begin{align}
\hat{B} = \sum_{j,l} B_{jl} \hat{a}^{\dagger j} \hat{a}^l.
\end{align}
Using $\hat{a}|0\rangle =0$, we obtain
\begin{align}
\hat{B}|0\rangle = \sum_j B_{j0} \hat{a}^{\dagger j} |0\rangle \
= \sum_j B_{j0} \sqrt{j!} |j\rangle =0.
\end{align}
This gives $B_{j0}=0$ for any $j$. Moreover, since $\hat{B} = \hat{B}^\dagger$, we obtain $B_{0l}=0$ for any $l$. In this way, $\hat{B}$ can be rewritten as
\begin{align}
\hat{B} &= \sum_{j,l\geq 1} B_{jl} \hat{a}^{\dagger j} \hat{a}^l \nonumber \\
&= \hat{a}^\dagger \left[ \sum_{j,l\geq 1} B_{jl} (\hat{a}^{\dagger})^{j-1} \hat{a}^{l-1} \right] \hat{a},
\end{align}
which indicates that there always exists at least one $\hat{a}^\dagger$ and one $\hat{a}$ in each term of $\hat{B}$.
Considering Eq.~\eqref{SMeq:B}, we now write $\hat{A}$ as
\begin{align}
\hat{A} &= \hat{U}_d \hat{B} \hat{U}_d^\dagger \nonumber \\
&= \left( \hat{U}_d \hat{a}^\dagger \hat{U}_d^\dagger \right) \left( \hat{U}_d \left( \sum_{j,l\geq 1} B_{jl} (\hat{a}^{\dagger})^{j-1} \hat{a}^{l-1} \right)  \hat{U}_d^\dagger  \right) \left( \hat{U}_d \hat{a} \hat{U}_d^\dagger \right) \nonumber \\
&= \frac{1}{2} \left( \hat{x} - i (\hat{p} - d g \hat{x}^{d-1}) \right) \hat{A}'  \left( \hat{x} + i (\hat{p} - d g \hat{x}^{d-1}) \right).
\end{align}
The left- and right-hand sides of $\hat{A}'$ has degree $d-1$ with the leading term $\hat{x}^{d-1}$.
Therefore, the order of $\hat{A}$ is at least $2d-2$, which conflicts with its actual order $2d-3$, i.e., no $\hat{M}'$ of degree at most $2d-4$ can satisfy Eq.~\eqref{SMeq:SarturationPsid}. Together with Eq.~\eqref{Smeq: kpsidupper}, we finally prove that
\begin{align}
k^{\star} (|\psi_d \rangle, \mathbf{G}) =2d-3.
\end{align}

We take $d=3$ as a representative example: For $d=3$, $|\psi_d\rangle$ corresponds to the cubic-phase state
\begin{align}
|\psi_{d=3} \rangle &= |\psi_{\rm cubic} \rangle = e^{i g \hat{x}^3} |0\rangle.
\end{align}
According to Eq.~\eqref{SMeq: QFIpsid} and Eq.~\eqref{SMeq: Goptpsid}, the maximum QFI and the corresponding optimal generator are
\begin{align}
F_Q[|\psi_{\rm cubic}\rangle , \mathbf{G}] &= 2+18 g^2, \\
\hat{G}_{\rm opt}(|\psi_{\rm cubic} \rangle ) &= \hat{p}. 
\end{align}
Using Eq.~\eqref{SMeq: psidMp}, we obtain the optimal measurement which fully extracts the QFI,
\begin{align}
\hat{M}_{\rm opt} (|\psi_{\rm cubic} \rangle) &= \frac{3 g \{ \hat{x} , \hat{p} \} }{2}  - 9g^2 \hat{x}^3 - \hat{x},
\end{align}
which has the measurement order of $3$.
Based on the numerical methods in SM Sec.~I,  we can obtain the nonlinear squeezing parameters for $k=\{1,2,3\}$,
\begin{align}
\chi_{(1)}^{-2}[|\psi_{\rm cubic}\rangle , \mathbf{G}, \mathbf{M}_{(1)}] &= 2 , \\
\chi_{(2)}^{-2}[|\psi_{\rm cubic}\rangle , \mathbf{G}, \mathbf{M}_{(2)}] &= \frac{ 2\left( 2+45 g^2 \right) }{ 2+27 g^2 } , \\
\chi_{(3)}^{-2} [|\psi_{\rm cubic}\rangle , \mathbf{G}, \mathbf{M}_{(3)}] &= F_Q[ |\psi_{\rm cubic}\rangle , \mathbf{G} ] = 2+18 g^2.
\end{align}
%

\subsubsection{4. Superposition of coherent states}

A finite superposition of coherent states, also named as a multi-head cat state, is
\begin{align}
    |\psi_M\rangle & =\sum_{j=1}^M c_j |\alpha_j\rangle, 
\end{align}
where $M\geq 2$,  $\alpha_i \neq \alpha_j$ for $i \neq j$, and $c_j \neq 0$. In the following, we prove that $k^{\star}(|\psi_M\rangle, \mathbf{G}) = \infty$ in CV displacement sensing, i.e., no measurement with finite order can fully extract the QFI.

Any linear generator $\hat{G} = n_x \hat{x} + n_p \hat{p}$ can be expressed in terms of $\{ \hat{a},\hat{a}^\dagger \}$,
\begin{align}\label{SMeq: Gaad}
\hat{G}  &= u \hat{a} + u^* \hat{a}^\dagger, 
\end{align}
where $u = (n_x -i n_p)/\sqrt{2} \neq 0$. 
Similarly, any $k$-th-order measurement $\hat{M} \in \text{span}(\mathbf{M}_{(k)})$ can be expressed as
\begin{align} \label{SMeq: psiMM}
\hat{M} &= \sum_{m+n \leq k } d_{mn} \left( \hat{a}^\dagger \right)^m \hat{a}^n,
\end{align}
where $d_{mn} \in \mathbb{C}$ and $d_{mn}=d_{nm}^*$. The pure-state saturation condition is
\begin{align} \label{SMeq: SaturationPsiM}
\left( \hat{M} - \langle \hat{M} \rangle \right) |\psi_M \rangle = ic \left( \hat{G} - \langle \hat{G} \rangle \right) |\psi_M \rangle.
\end{align}
We introduce an auxiliary operator
\begin{align}
\hat{A} := \hat{M} - \langle \hat{M} \rangle - ic \left( \hat{G} - \langle \hat{G} \rangle \right).
\end{align}
If there exists a measurement $\hat{M}$ in Eq.~\eqref{SMeq: psiMM} satisfying Eq.~\eqref{SMeq: SaturationPsiM}, $\hat{A}$ must satisfy
\begin{align} \label{SMeq: SaturationPsiMA}
\hat{A} |\psi_M \rangle =0.
\end{align}

For an arbitrary coherent state $|\beta\rangle$,  $\langle \beta | \hat{A} |\alpha_j\rangle$ can be expressed as
\begin{align} \label{SMeq: betaAalphaj}
\langle \beta | \hat{A} |\alpha_j\rangle &= \langle \beta | \left[ \hat{M} - \langle \hat{M} \rangle - ic \left( \hat{G} - \langle \hat{G} \rangle \right) \right]  |\alpha_j\rangle \nonumber \\
&=  \sum_{m+n \leq k } d_{mn} \langle \beta | \left( \hat{a}^\dagger \right)^m \hat{a}^n  |\alpha_j \rangle - \langle \hat{M} \rangle \langle \beta | \alpha_j \rangle - ic \langle \beta | \left( u \hat{a} +u^* \hat{a}^\dagger \right) |\alpha_j \rangle + ic \langle \hat{G} \rangle \langle \beta | \alpha_j \rangle \nonumber \\
&= \left(  \sum_{m+n \leq k } d_{mn}  \left( \beta^* \right)^m \alpha_j^n - \langle \hat{M} \rangle -ic\left( u \alpha_j + u^* \beta^* \right) + ic \langle \hat{G} \rangle   \right) \langle \beta| \alpha_j \rangle \nonumber \\
&= \mathcal{A}_j (\beta^*) \langle \beta| \alpha_j\rangle,
\end{align}
where we introduce a polynomial of finite degree in $\beta^*$,
\begin{align}
\mathcal{A}_j (\beta^*):= \sum_{m+n \leq k } d_{mn}  \left( \beta^* \right)^m \alpha_j^n - \langle \hat{M} \rangle -ic\left( u \alpha_j + u^* \beta^* \right) + ic \langle \hat{G} \rangle.
\end{align}
Eq.~\eqref{SMeq: SaturationPsiMA} thus gives
\begin{align}\label{SMeq:PsiMbAM}
\langle \beta | \hat{A} |\psi_M \rangle &= \sum_{j=1}^M c_j \mathcal{A}_j(\beta^*) \langle \beta| \alpha_j \rangle =0,
\end{align}
for any $\beta\in\mathbb{C}$.

We now set $\beta=|\beta|e^{i\vartheta}$. In phase space, we define the projection of $\alpha_j$ along the direction $\vartheta$ as
\begin{align}
\mathcal{L}_j = \text{Re}\left( e^{-i\vartheta} \alpha_j \right).
\end{align}
Since Eq.~\eqref{SMeq:PsiMbAM} holds for any $\beta$, we now choose a angle $\vartheta$, so that $\mathcal{L}_i \neq \mathcal{L}_j$ for any $i,j$. Without loss of generality, we relabel $|\alpha_j \rangle$ such that
\begin{align}
\mathcal{L}_1 > \mathcal{L}_2 > \cdots > \mathcal{L}_M.
\end{align}
Since $c_1 \neq 0$ and $\langle \beta | \alpha_j \rangle \neq 0$, Eq.~\eqref{SMeq:PsiMbAM} can be reexpressed as
\begin{align} \label{SMeq: RepeatStart}
\mathcal{A}_1 (\beta^*) &= -\frac{1}{c_1} \sum_{j=2}^M c_j \mathcal{A}_j (\beta^* ) \frac{ \langle \beta|\alpha_j \rangle }{ \langle \beta|\alpha_1 \rangle }.
\end{align}
When $|\beta| \rightarrow \infty$, 
\begin{align}
\lim_{|\beta| \rightarrow \infty} \frac{ | \langle \beta | \alpha_j \rangle | }{ | \langle \beta | \alpha_1 \rangle | } &= \lim_{|\beta| \rightarrow \infty} e^{ \frac{ |\alpha_1|^2 - |\alpha_j|^2 }{2} } e^{- |\beta| (\mathcal{L}_1 - \mathcal{L}_j ) } =0,
\end{align}
which yields
\begin{align}\label{SMeq: RepeatEnd}
\lim_{|\beta| \rightarrow \infty} \mathcal{A}_1 (\beta^*) =0.
\end{align}
Because $\mathcal{A}_1(\beta^*)$ is a polynomial of $\beta^*$, it can only be solved as
\begin{align}
\mathcal{A}_1 (\beta^*) = 0.
\end{align}
Similarly, by repeating the same steps in Eq.~\eqref{SMeq: RepeatStart}-Eq.~\eqref{SMeq: RepeatEnd} for $j=2,3,...,M$, we can finally obtain
\begin{align}
\mathcal{A}_j (\beta^*) =0,
\end{align}
for all $j=(1,2,\cdots,M)$. According to Eq.~\eqref{SMeq: betaAalphaj}, we thus obtain 
\begin{align}\label{SMeq: bAaj0}
\langle \beta | \hat{A} |\alpha_j \rangle = \mathcal{A}_j(\beta^*) \langle \beta|\alpha_j \rangle = 0,
\end{align}
for any $\beta\in\mathbb{C}$ and $j=1,\cdots,M$.

Using $\hat{M} = \hat{M}^\dagger$ and $\hat{G} = \hat{G}^\dagger$, we have
\begin{align}
\hat{A}^\dagger-\hat{A} = 2ic( \hat{G} - \langle\hat{G}\rangle).
\end{align}
Choosing $\beta = \alpha_i$ and $\beta = \alpha_j$ ($i\neq j$), we thus write
\begin{align}
\langle \alpha_i| \hat{A}^\dagger - \hat{A} | \alpha_j \rangle &= 2ic \left( u \alpha_j + u^* \alpha_i^* - \langle \hat{G} \rangle \right) \langle \alpha_i | \alpha_j \rangle = 0, \\
\langle \alpha_j| \hat{A}^\dagger - \hat{A} | \alpha_j \rangle &= 2ic \left( u \alpha_j + u^* \alpha_j^* - \langle \hat{G} \rangle \right) \langle \alpha_j | \alpha_j \rangle = 0.
\end{align}
Here we use $\langle \alpha_i | \hat{A}^\dagger | \alpha_j\rangle = \langle \alpha_j | \hat{A}| \alpha_i \rangle^* = 0$.
Since $c\neq 0$ and $\langle \alpha_i | \alpha_j \rangle \neq 0$, we obtain that
\begin{align}
    u^* \left( \alpha_i^* - \alpha_j^* \right) = 0,
\end{align}
which contradicts the assumptions of $u\neq0$ and $\alpha_i \neq \alpha_j$.
This indicates that, for any linear generator $\hat{G}$, no measurement of finite order can satisfy the pure-state condition in Eq.~\eqref{SMeq: SaturationPsiM}. 
We thus prove that 
\begin{align}
    k^{\star} (|\psi_M\rangle, \mathbf{G}) = \infty.
\end{align}

\subsection{B. Mixed CV states}

\subsubsection{1. Mixed Gaussian states}

Any mixed Gaussian state can be expressed by
\begin{align}
\rho_{\rm G} &= \hat{U}_{\rm G} \rho_{\rm T} \hat{U}_{\rm G}^\dagger,
\end{align}
where $\rho_{\rm T}$ denotes the thermal state with mean population $n_T$, and $\hat{U}_{\rm G}= \hat{D}(\alpha)\hat{S}(\zeta)$ is a Gaussian unitary.  Explicitly, the number-state representation of thermal states is given by
\begin{align}
\rho_T &= \sum_{m=0}^{\infty} \frac{n_T^m}{ (n_T + 1)^{m+1} } |m\rangle \langle m| \nonumber \\
&= \left( 1 -\lambda_T \right) \sum_{m=0}^{\infty} \lambda_T^m |m\rangle \langle m|,
\end{align}
with $\lambda_T= n_T/(n_T+1)$.

We first investigate the thermal states. The corresponding saturation condition is
\begin{align}\label{SMeq: SaturationrhoT}
\left( \hat{M}_{\rm T} - \langle \hat{M}_{\rm T} \rangle \right) \sqrt{\rho_{\rm T}} &= b \hat{L}_{\rm T} \sqrt{\rho_{\rm T}}, 
\end{align}
where $\hat{M}_{\rm T}$ is the measurement and $\hat{L}_{\rm T}$ is the SLD operator. For any linear generator $\hat{G}=n_x \hat{x}+n_p \hat{p} = u\hat{a}+u^*\hat{a}^\dagger$ in Eq.~\eqref{SMeq: Gaad}, the SLD operator can be written as
\begin{align} \label{SMeq: SLDG}
\frac{1}{2}\{ \hat{L}_{\rm T}, \rho_{\rm T} \} = -i[ \hat{G}, \rho_{\rm T} ].
\end{align}
Its right-hand side can be expressed by
\begin{align}\label{SMeq: GrT}
-i[ \hat{G}, \rho_{\rm T} ] &= -i u [\hat{a}, \rho_{\rm T}] - i u^* [\hat{a}^\dagger, \rho_{\rm T}] \nonumber \\
&= - i u\left( - (1-\lambda_T) \rho_{\rm T} \hat{a} \right) -iu^*\left( (1-\lambda_T) \hat{a}^\dagger \rho_{\rm T} \right) \nonumber \\
&= i (1-\lambda_T) \left( u \rho_{\rm T} \hat{a} - u^* \hat{a}^\dagger \rho_{\rm T} \right).
\end{align}
Since Eq.~\eqref{SMeq: GrT} involves only $\rho_{\rm T} \hat{a}$ and $\hat{a}^\dagger \rho_{\rm T}$, we can construct a linear SLD operator of the form
\begin{align}
\hat{L}_{\rm T} &= l \hat{a} + l^* \hat{a}^\dagger,
\end{align}
where $l\in \mathbb{C}$. 
The left-hand-side of Eq.~\eqref{SMeq: SLDG} then becomes 
\begin{align} \label{SMeq: LTrT}
\frac{1}{2} \{ \hat{L}_{T}, \rho_{\rm T} \} &= \frac{l}{2} \{ \hat{a}, \rho_{\rm T} \} + \frac{l^*}{2} \{ \hat{a}^\dagger, \rho_{\rm T} \} \nonumber \\
&= \frac{1 + \lambda_{\rm T} }{2} \left( l \rho_{\rm T} \hat{a} + l^* \hat{a}^\dagger \rho_{\rm T} \right).
\end{align}
By comparing Eq.~\eqref{SMeq: GrT} and Eq.~\eqref{SMeq: LTrT}, we obtain the SLD operator
\begin{align}
\hat{L}_{\rm T} &= 2i \frac{ 1- \lambda_T }{ 1+\lambda_T } (u \hat{a}-u^*\hat{a}^\dagger) \nonumber \\
&= \frac{2}{2n_T+1} \left( n_p \hat{x} - n_x \hat{p} \right).
\end{align}
Here we use $u=(n_x-in_p)/\sqrt{2}$ and $\lambda_T=n_T/(n_T+1)$. The form of the SLD operator naturally implies a linear measurement
\begin{align}
\hat{M}_{\rm T} &= n_p \hat{x} - n_x \hat{p}.
\end{align}
Since $\langle \hat{M}_T \rangle = 0$ for any thermal state, we have
\begin{align}
\left( \hat{M}_{\rm T} - \langle \hat{M}_{\rm T} \rangle \right) \sqrt{\rho_{\rm T}} &= \left( n_p \hat{x} - n_x \hat{p} \right) \sqrt{\rho_{\rm T}} \nonumber \\
&= \frac{2n_T +1}{2} \hat{L}_T \sqrt{\rho_{\rm T}},
\end{align}
which satisfies the saturation condition in Eq.~\eqref{SMeq: SaturationrhoT} with $b=(2n_T + 1)/2$. Since $\hat{G}$ can be arbitrary linear generator, we obtain
\begin{align}
\tilde{k}^{\star}(\rho_{\rm T}, \hat{x} ) = \tilde{k}^{\star}(\rho_{\rm T}, \hat{p} ) = 1.
\end{align}
Finally, using the property of Gaussian unitaries in Eq.~\eqref{SMeq:UGbound}, we obtain
\begin{align}
\tilde{k}^{\star} (\hat{U}_{\rm G} \rho_{\rm T} \hat{U}_{\rm G}^\dagger, \hat{G} ) \leq \max\{ \tilde{k}^{\star}(\rho_{\rm T}, \hat{x} ), \tilde{k}^{\star}(\rho_{\rm T}, \hat{p} ) \} =1.
\end{align}
Consequently, the metrological rank for any mixed Gaussian state is
\begin{align}
k^{\star}(\rho_{\rm G},\mathbf{G} ) =1.
\end{align}
%

\subsubsection{2. Classical mixture of two squeezed vacuum states}

We consider a mixture of two squeezed vacuum (SV) states
\begin{align}
\rho_{\rm c-SV} &= p |\psi_+ \rangle \langle \psi_+ | + (1-p) |\psi_-\rangle \langle \psi_- |, 
\end{align}
where $0<p<1$. The two SV states $|\psi_{\pm} \rangle = \hat{S}(\pm s) |0\rangle$ with the squeezing operator $\hat{S}(\pm s) = \exp{\left[ \pm \frac{s}{2}\left( \hat{a}^2 - \hat{a}^{\dagger 2} \right) \right]}$  have the same squeezing strength ($s>0$) but orthogonal squeezing  directions.

For $\mathbf{G}=\{ \hat{x}, \hat{p} \}$, the covariance matrix of $\rho_{\rm c-SV}$ is 
\begin{align}
\boldsymbol{\Gamma}[\rho_{\rm c-SV}, \mathbf{G}] &= p \boldsymbol{\Gamma} [|\psi_+\rangle, \mathbf{G}] + (1-p)\boldsymbol{\Gamma} [|\psi_-\rangle, \mathbf{G}] \nonumber \\
&= \frac{1}{2} \left( \begin{matrix}
p e^{-2s} + (1-p) e^{2s} & 0 \\
0 & p e^{2s} + (1-p) e^{-2s}
\end{matrix} \right).
\end{align}
For a linear generator $\hat{G}=n_x \hat{x} + n_p \hat{p}$, the corresponding QFI is
\begin{align}
F_Q[\rho_{\rm c-SV},\hat{G}]  = 2\left[ n_x^2 \left( p e^{-2s} + (1-p)e^{2s} \right) + n_p^2\left( p e^{2s} + (1-p)e^{-2s} \right) \right].
\end{align}
In the case of equal weights $p=1/2$, the QFI becomes $F_Q[\rho_{\rm c-SV}(p=1/2), \mathbf{G}] = 2\cosh(2s)$, and the optimal generator can be along any direction in the $xp$-plane. In the following, we prove that the minimum measurement order required to fully capture the maximum QFI is five, $k^{\star}(\rho_{\rm c-SV}, \mathbf{G})=5$.

The mixed-state saturation condition is
\begin{align} \label{SMeq: SaturationrhocSV}
\left( \hat{M} - \langle \hat{M} \rangle \right) \sqrt{\rho_{\rm c-SV}} &= b \hat{L} \sqrt{\rho_{\rm c-SV}},
\end{align}
where the SLD operator $\hat{L}$ is associated with the generator $\hat{G}$,
\begin{align}\label{SMeq: LGcSV}
\frac{1}{2} \{ \hat{L}, \rho_{\rm c-SV} \} = -i [ \hat{G}, \rho_{\rm c-SV}]. 
\end{align}
Both SV states contains only even-number Fock states, $|\psi_\pm \rangle \in \text{span}\{ |0\rangle, |2\rangle,\cdots \}$, whereas the linear generator $\hat{G}$ is an odd-parity operator. Consequently,
\begin{align} \label{SMeq: psiiGpsij}
\langle \psi_i | \hat{G} |\psi_j \rangle =0,
\end{align}
for any $i,j \in \{ +,- \}$, which also implies $\langle \hat{G} \rangle_{\rho_{\rm c-SV}} = 0$. 
We now introduce a projection operator $\hat{\Pi}$ on the support space $\mathcal{H} (\rho_{\rm c-SV}) = \text{span}\{ |\psi_+ \rangle, |\psi_-\rangle \} $, such that $\hat{\Pi} \rho_{\rm c-SV} = \rho_{\rm c-SV} \hat{\Pi} = \rho_{\rm c-SV}$.  Eq.~\eqref{SMeq: psiiGpsij} gives $\hat{\Pi} \hat{G} \hat{\Pi}=0$.
We thus construct an SLD operator in the form of
\begin{align}
\hat{L} = -2i [ \hat{G}, \hat{\Pi} ],
\end{align}
so that it is a valid operator that satisfies Eq.~\eqref{SMeq: LGcSV}, i.e.,
\begin{align}
\frac{1}{2} \{ \hat{L}, \rho_{\rm c-SV} \} &= -i \left( \hat{G} \hat{\Pi} \rho_{\rm c-SV} - \hat{\Pi} \hat{G} \rho_{\rm c-SV} + \rho_{\rm c-SV} \hat{G} \hat{\Pi} - \rho_{\rm c-SV} \hat{\Pi} \hat{G} \right) = -i \left[ \hat{G}, \rho_{\rm c-SV} \right],
\end{align}
where we use $\hat{\Pi} \hat{G} \rho_{\rm c-SV} = \hat{\Pi} \hat{G} \hat{\Pi} \rho_{\rm c-SV}  = 0$ and $\rho_{\rm c-SV} \hat{G} \hat{\Pi} = \rho_{\rm c-SV} \hat{\Pi} \hat{G} \hat{\Pi} =0$. Acting on $\sqrt{\rho_{\rm c-SV}}$, it reads
\begin{align}
\hat{L} \sqrt{\rho_{\rm c-SV}} &= -2i (\hat{G} \hat{\Pi} - \hat{\Pi} \hat{G}) \sqrt{\rho_{\rm c-SV}} \nonumber \\
&= -2i \hat{G} \sqrt{\rho_{\rm c-SV}}.
\end{align}
Eq.~\eqref{SMeq: SaturationrhocSV} can then be reexpressed as 
\begin{align}
\left( \hat{M} - \langle \hat{M} \rangle + 2ib \hat{G}  \right) \sqrt{\rho_{\rm c-SV}} = 0.
\end{align}
Since two SV states are linearly independent, this condition must hold on each of the two branches, i.e.,
\begin{align}
\left( \hat{M} - \langle \hat{M} \rangle + 2ib \hat{G}  \right) |\psi_{\pm} \rangle = 0.
\end{align}
Without loss of generality, we set $\langle \hat{M} \rangle_{\rho_{\rm c-SV}} = 0$ and $b= -1/2$, and obtain
\begin{align}\label{SMeq: SaturationPsiplus}
\hat{M} |\psi_+ \rangle &= i \hat{G} |\psi_+\rangle, \\ \label{SMeq: SaturationPsiminus}
\hat{M} |\psi_- \rangle &= i \hat{G} |\psi_-\rangle.
\end{align}
We have thus reduced the mixed-state saturation condition in Eq.~\eqref{SMeq: SaturationrhocSV} to two pure-state saturation conditions, which must be simultaneously satisfied by the same measurement $\hat{M}$.

To construct such measurement, we now introduce two auxiliary operators
\begin{align}
\hat{b}_{+} &= \hat{S}(s) \hat{a} \hat{S}^\dagger (s) , \\
\hat{b}_{-} &= \hat{S}(-s) \hat{a} \hat{S}^\dagger (-s).
\end{align}
Under the Bogoliubov transformations, they yield
\begin{align}
\hat{b}_{+} &= \cosh{(s)} \hat{a} + \sinh{(s)} \hat{a}^\dagger ,\\
\hat{b}_{-} &= \cosh{(s)} \hat{a} - \sinh{(s)} \hat{a}^\dagger .
\end{align}
These operators satisfy $\hat{b}_{\pm} |\psi_{\pm} \rangle = 0$ and $[\hat{b}_{\pm} , \hat{b}_{\pm}^\dagger ]=1$. These Bogoliubov transformations further give
\begin{align}
\hat{b}_+ &= \cosh{(2s)} \hat{b}_- + \sinh{(2s)} \hat{b}_-^\dagger , \\
\hat{b}_+^\dagger &= \cosh{(2s)} \hat{b}_-^\dagger + \sinh{(2s)} \hat{b}_-.
\end{align}

We first construct a measurement satisfying the saturation condition for the first branch $|\psi_+\rangle$ in Eq.~\eqref{SMeq: SaturationPsiplus}. An arbitrary linear generator $\hat{G} = n_x \hat{x} + n_p \hat{p}$ can be expressed in terms of $\{ \hat{b}_+, \hat{b}_+^\dagger \}$,
\begin{align}
\hat{G} &= g_+ \hat{b}_+^\dagger + g_+^* \hat{b}_+,
\end{align}
where $g_+= (n_x e^{-s}+in_p e^s)/\sqrt{2}$. According to Eq.~\eqref{SMeq: SaturationPsiplus}, a linear measurement can be constructed as
\begin{align}
\hat{Y}_+ &= i \left( g_+ \hat{b}_+^\dagger - g_+^* \hat{b}_+ \right) = - n_p e^{2s} \hat{x} + n_x e^{-2s} \hat{p}.
\end{align}
Replacing $s$ with $-s$, we obtain the linear measurement for the other branch, $\hat{Y}_-  = - n_p e^{-2s} \hat{x} + n_x e^{2s} \hat{p}$. Since $s>0$, $\hat{Y}_+ \neq \hat{Y}_-$.
Although $\hat{Y}_+$ satisfies Eq.~\eqref{SMeq: SaturationPsiplus}, it does not simultaneously satisfy the saturation condition for the second branch in Eq.~\eqref{SMeq: SaturationPsiminus}. 
To satisfy both conditions simultaneously, we introduce a Hermitian operator $\hat{K}$ to the measurement $\hat{M} = \hat{Y}_+ + \hat{K}$. To preserve the saturation condition in Eq.~\eqref{SMeq: SaturationPsiplus}, this operator must satisfy $\hat{K} |\psi_+\rangle =0$. 
For a measurement operator $\hat{M}$ of order at most $k$, $\hat{K}$ can be expressed in the normal ordering as
\begin{align}
\hat{K} = \sum_{m+n \leq k} K_{mn} \left( \hat{b}_+^\dagger \right)^m \hat{b}_+^n,
\end{align}
with $K_{mn} = K_{nm}^*$. Following the same methods in SM Sec.~III.A.3, we use $\hat{b}_+|\psi_+\rangle = 0$ to obtain
\begin{align}
\hat{K}|\psi_+ \rangle &= \sum_m K_{m0} \left( \hat{b}_+^\dagger \right)^m |\psi_+ \rangle = \sum_{m} K_{m0} \sqrt{m!}|m_+\rangle = 0.
\end{align}
Here we introduce the squeezed Fock states
\begin{align}
|m_{\pm} \rangle := \frac{ \left( \hat{b}_{\pm}^\dagger \right)^m }{\sqrt{m!}} |\psi_{\pm} \rangle = \hat{S}(\pm s)|m\rangle.
\end{align}
Since the states $|m_+\rangle$ form an orthogonal basis, we have $K_{m0}=0$ for all $m$. Using $\hat{K}=\hat{K}^\dagger$, we also have $K_{0n} = K_{n0}^*=0$. Consequently, $\hat{K}$ can be expressed as
\begin{align}
\hat{K} &= \sum_{\substack{ m,n \geq 1 \\ \text{s.t. } m+n \leq k }} K_{mn} \left( \hat{b}_+^\dagger \right)^m  \hat{b}_+^n 
= \hat{b}_+^\dagger \left( \sum_{\substack{ m,n \geq 1 \\ \text{s.t. } m+n \leq k }} K_{mn} \left( \hat{b}_+^\dagger \right)^{m-1}  \hat{b}_+^{n-1} \right) \hat{b}_+ 
= \hat{b}_+^\dagger \hat{K}' \hat{b}_+ ,
\end{align}
where $\hat{K}'$ is a Hermitian operator with measurement order at most $k-2$.

We have proved that any measurement in the form $\hat{M} = \hat{Y}_+ + \hat{b}_+^\dagger \hat{K}' \hat{b}_+$ can satisfy the saturation condition in Eq.~\eqref{SMeq: SaturationPsiplus}.
For the next step, we need to construct $\hat{K}'$ so that the same measurement can also satisfy the saturation condition in Eq.~\eqref{SMeq: SaturationPsiminus}. Using $\hat{M} = \hat{Y}_+ + \hat{b}_+^\dagger \hat{K}' \hat{b}_+$, Eq.~\eqref{SMeq: SaturationPsiminus} reads
\begin{align} \label{SMeq: bKbpminus}
\hat{b}_+^\dagger \hat{K}' \hat{b}_+ |\psi_- \rangle &= (i\hat{G} - \hat{Y}_+ ) |\psi_-\rangle \nonumber \\
&= 2i g_+^* \hat{b}_+ |\psi_- \rangle.
\end{align}
Since $\hat{b}_+ |\psi_-\rangle = \left( \cosh{(2s)} \hat{b}_- + \sinh{(2s)} \hat{b}_-^\dagger \right) |\psi_-\rangle = \sinh{(2s)} |1_-\rangle $ and $|1_-\rangle = \frac{1}{ \cosh{(2s)} } \hat{b}_+^\dagger |0_-\rangle $, Eq.~\eqref{SMeq: bKbpminus} becomes
\begin{align}
\hat{b}_+^\dagger  \left( \hat{K}' |1_-\rangle -  \frac{2i g_+^*}{\cosh{(2s)}}  |0_-\rangle \right) = 0,
\end{align}
which gives 
\begin{align} \label{SMeq: Kp1minus}
\hat{K}' |1_-\rangle = \nu  |0_-\rangle,
\end{align}
with $\nu:= 2i g_+^*/ \cosh{(2s)} (\nu \neq 0)$. To identify the minimum measurement order of $\hat{M}$, we need to find the minimum order of $\hat{K}'$ that satisfies Eq.~\eqref{SMeq: Kp1minus}.

We first show that $\hat{K}'$ of order at most two cannot satisfy Eq.~\eqref{SMeq: Kp1minus}. In this case, $\hat{K}'$ takes the form of
\begin{align}
\hat{K}' = c_0 \hat{I} + c_1 \hat{b}_{-} + c_1^* \hat{b}^\dagger_{-} + c_2 \hat{b}^2_{-} + c_2^* \hat{b}^{\dagger 2}_{-} + c_3 \hat{b}^\dagger_{-} \hat{b}_{-},
\end{align}
where $c_0,c_3\in\mathbb{R}$ and $c_1,c_2\in\mathbb{C}$.
It gives
\begin{align} 
\hat{K}'|1_-\rangle &= c_1|0_-\rangle + (c_0 + c_3) |1_-\rangle + \sqrt{2} c_1^* |2_-\rangle + \sqrt{6} c_2^* |3_-\rangle = \nu |0_-\rangle.
\end{align}
Its solution $\nu=c_1=c_1^*=0$ contradicts the assumptions of $ \nu \neq 0$. Therefore, $\hat{K}'$ must have a measurement order of at least three. Since $\hat{M}=\hat{Y}_+ + \hat{b}_+^\dagger \hat{K}' \hat{b}_+$ contains $\hat{b}_+^\dagger$ and $\hat{b}_+$, no measurement of order at most four can satisfy Eq.~\eqref{SMeq: SaturationPsiplus} and Eq.~\eqref{SMeq: SaturationPsiminus} simultaneously. Therefore, for any linear generator, we obtain the lower bound $\tilde{k}^{\star}(\rho_{\rm c-SV}, \hat{G}) \geq 5$.

We then construct a third-order $\hat{K}'$ to satisfy Eq.~\eqref{SMeq: Kp1minus}. To produce the term $|0_-\rangle$ in Eq.~\eqref{SMeq: Kp1minus}, we first introduce the linear term $\nu \hat{b}_{-} + \nu^* \hat{b}^\dagger_{-} $, which gives $\left( \nu \hat{b}_{-} + \nu^* \hat{b}^\dagger_{-}  \right) |1_- \rangle = \nu |0_-\rangle + \sqrt{2} \nu^* |2_-\rangle$. It is necessary to produce the term $|0_-\rangle$, but also introduces an additional term $\sqrt{2} \nu^*|2_- \rangle$. To remove $|2_-\rangle$,  we introduce the third-order term $(-\nu \hat{n}_{-} \hat{b}_{-}  - \nu^* \hat{b}^\dagger_{-} \hat{n}_{-} )$ with $\hat{n}_- = \hat{b}_-^\dagger \hat{b}_-$ to construct the third-order measurement
\begin{align}
\hat{K}' &= \nu\hat{b}_{-} + \nu^* \hat{b}^\dagger_{-} - \nu \hat{n}_{-} \hat{b}_{-} - \nu^* \hat{b}^\dagger_{-} \hat{n}_{-}.
\end{align}
It satisfies Eq.~\eqref{SMeq: Kp1minus}, i.e.,
\begin{align}
\hat{K}'|1_-\rangle &= \left( \nu\hat{b}_{-} + \nu^* \hat{b}^\dagger_{-} - \nu \hat{n}_{-} \hat{b}_{-} - \nu^* \hat{b}^\dagger_{-} \hat{n}_{-} \right) |1_-\rangle \nonumber \\
&= \nu |0_-\rangle + \sqrt{2} \nu^* |2_-\rangle - 0 - \sqrt{2} \nu^* |2_-\rangle \nonumber \\
&= \nu |0_-\rangle.
\end{align}
In this way, we prove that a fifth-order measurement in the form of
\begin{align}
\hat{M} &= \hat{Y}_+ + \hat{b}_+^\dagger \left( \nu (1-\hat{n}_-) \hat{b}_- + \nu^* \hat{b}_-^\dagger (1-\hat{n}_-) \right) \hat{b}_+
\end{align}
is able to satisfy Eq.~\eqref{SMeq: SaturationPsiplus} and Eq.~\eqref{SMeq: SaturationPsiminus} simultaneously. Combining with $\tilde{k}^{\star}(\rho_{\rm c-SV}, \hat{G}) \geq 5$, we finally obtain the metrological rank for $\rho_{\rm c-SV}$
\begin{align}
k^{\star}( \rho_{\rm c-SV}, \mathbf{G} ) = 5.
\end{align}

\subsection{C. Comparison with other non-Gaussian quantifiers}
Different quantifiers capture different aspects of non-Gaussianity. In this section, we review some established non-Gaussianity quantifiers and compare them with the metrological rank using pure Fock states as an example.

The non-Gaussian quantifier based on Hilbert-Schmidt distance $\delta_{\rm HS}$~\cite{GenoniPRA2007} is defined as the squared Hilbert-Schmidt distance normalized by the purity of the state,
\begin{align}
\delta_{\rm HS} &:= \frac{D_{\rm HS}^2 [\rho,\rho_{\rm G}]}{ \text{Tr}[\rho^2]}, 
\end{align}
where $\rho_{\rm G}$ is the Gaussian state with the same covariance matrix and the same vector of first-order moments as $\rho$, $D_{\rm HS}[\rho, \rho_{\rm G} ]$ denotes the Hilbert-Schmidt distance between $\rho$ and $\rho_{\rm G}$, and $D^2_{\rm HS}[\rho, \rho_{\rm G} ] = \frac{1}{2} \text{Tr}[(\rho-\rho_{\rm G})^2]$.

The non-Gaussian quantifier based on quantum relative entropy~\cite{GenoniPRA2008,MarianPRA2013} is defined as the minimal quantum relative entropy between $\rho$ and any Gaussian state,
\begin{align}
\delta_{\rm Q}:= \min_{\rho_{\rm G} \in \mathcal{G}} \mathcal{S}(\rho|\rho_{\rm G}),
\end{align}
where $\mathcal{G}$ denotes the set of all Gaussian states, $\mathcal{S}(\rho|\rho_{\rm G}) = \text{Tr}[\rho \log{(\rho)}] - \text{Tr}[\rho \log{(\rho_{\rm G})}] $ is the relative entropy between $\rho$ and $\rho_{\rm G}$. 

The non-Gaussian quantifier based on Wehrl entropy ~\cite{IvanQIP2012} is
\begin{align}
\delta_{\rm W} &:= H_{\rm W}(\rho_{\rm G}) - H_{\rm W} (\rho),
\end{align}
where $\rho_{\rm G}$ has the same first and second-order moments as $\rho$, and $H_{\rm W}=- \frac{1}{\pi} \int Q(\alpha) \log{Q(\alpha)} d^2 \alpha $ with the Husimi Q function $Q(\alpha)=\langle \alpha | \rho |\alpha \rangle$ is the Wehrl entropy of the given state.

\begin{figure*}[t]
	\begin{center}
		\includegraphics[width=0.5\textwidth]{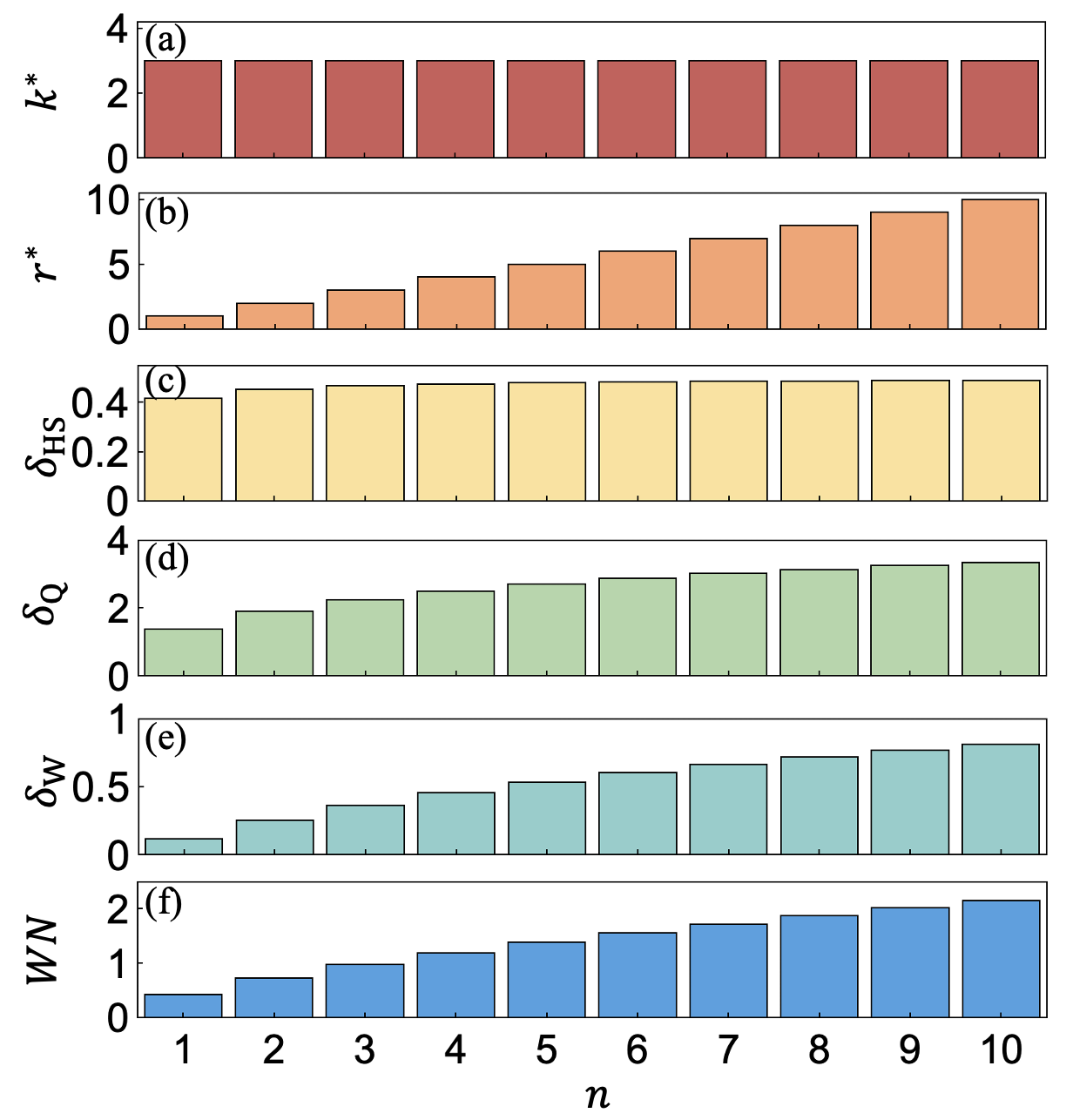}
	\end{center}
	\caption{Comparison of different non-Gaussianity quantifiers for Fock states $|n\rangle$ with $n=1,\cdots,10$: (a) the metrological rank $k^{\star}$, (b) the stellar rank $r^{\star}$, the quantifiers based on (c) Hilbert-Schmidt distance $\delta_{\rm HS}$~\cite{GenoniPRA2007}, (d) quantum relative entropy $\delta_{\rm Q}$~\cite{GenoniPRA2008,MarianPRA2013}, (e) Wehrl entropy $\delta_{\rm W}$~\cite{IvanQIP2012}, and (f) Wigner negativity $WN$~\cite{KenfackJOB2004}.   }
	\label{SMfig:NGquantifiers}
\end{figure*}

Another distinctive feature of non-Gaussian states is that their Wigner functions may take negative values. The Wigner negativity is quantified as twice the volume of the negative part of the Wigner function $W(x,p)$~\cite{KenfackJOB2004},
\begin{align}
WN &= \int |W(x,p)| \text{d}x \text{d}p -1.
\end{align}
$WN$ quantifies the departure of the Wigner function from a classical probability distribution. It serves as an indicator of non-classicality and a necessary resource for CV quantum computation~\cite{TakagiPRA2018,FrancescoPRA2018,MariPRL2012}.

We now consider the pure Fock state $|n\rangle$ as an example. These quantifiers yield
\begin{align}
\delta_{\rm HS} (|n\rangle) &= \frac{1}{2} \left( 1+ \frac{1}{2n+1} \right) - \frac{1}{ n+1 } \left( \frac{n}{n+1} \right)^n, \\
\delta_{\rm Q} (|n\rangle) &= (n+1)\log{(n+1)} -n\log{(n)} , \\
\delta_{\rm W} (|n\rangle) &= \log{(n+1)} - n - \log{(n!)} + n \left( \sum_{k=1}^n \frac{1}{k} - \gamma_{\rm Euler} \right), \\
WN (|n\rangle) &= \int \big| \frac{(-1)^n}{\pi} \exp{[-(x^2+p^2)]} L_n[2(x^2 +p^2)] \big| \text{d}x \text{d}p -1,
\end{align}
where $\gamma_{\rm Euler}\approx 0.5772$ is the Euler constant, and $L_n$ denotes the Laguerre polynomial of the $n$-th order. 

Together with the metrological rank $k^{\star}(|n\rangle) =3$ and the stellar rank $r^{\star}(|n\rangle) = n$, we compare these different quantifiers in Fig.~\ref{SMfig:NGquantifiers}. 
The stellar rank, the distance- and entropy-based measures, and the Wigner negativity all increase monotonically with $n$, reflecting a growth of non-Gaussian cost of state generation, departure from the Gaussian reference, and non-classicality, respectively.
However, the metrological rank remains constant, revealing the readout cost is independent with $n$.
This comparison highlights the complementary role of the metrological rank in characterizing non-Gaussianity from the perspective of readout complexity.

\section{IV.\quad Rotation sensing in collective spin systems}

\subsection{A. Paradigmatic examples with exact metrological ranks}

\subsubsection{1. Coherent spin states}

A coherent spin state (CSS) of $N$ atoms can be expressed as
\begin{align}
|\psi_{\rm CSS} (\varphi, \vartheta) \rangle = \otimes_{i=1}^N \left( \cos{(\vartheta/2)} |0\rangle + e^{i\varphi} \sin{(\vartheta/2)} |1\rangle  \right),
\end{align}
which is polarized along the direction $( \sin{\vartheta} \cos{\varphi}, \sin{\vartheta} \sin{\varphi}, \cos{\vartheta} )$. In the collective-spin basis, it can be written as $|\psi_{\rm CSS} (\varphi, \vartheta) \rangle = e^{-i\varphi \hat{S}_z} e^{-i\vartheta \hat{S}_y} |j,j\rangle$. Without loss of generality, we investigate the CSS state polarized in the $z$ direction, 
\begin{align}
|\psi_{\rm CSS} \rangle = |j,j\rangle.
\end{align}

In the collective-spin basis, the collective raising and lowering operators act as
\begin{align}
\hat{S}_+ |j,m\rangle &= c_+ |j, m+1\rangle, \\
\hat{S}_- |j,m\rangle &= c_- |j, m-1\rangle,
\end{align}
with the coefficients
\begin{align}
c_+ &= \sqrt{(j-m)(j+m+1)} , \\
c_- &= \sqrt{(j+m)(j-m+1)} ,
\end{align}
where $j=N/2$ and $m=-j,-j+1,\cdots, j$.

For $\mathbf{G}=\{\hat{S}_x, \hat{S}_y, \hat{S}_z \}$, the covariance matrix of the QFI for the CSS state is
\begin{align}
\boldsymbol{\Gamma}_Q [ |\psi_{\rm CSS} \rangle , \mathbf{G} ] &= 
N \left( \begin{matrix}
1 & 0 & 0 \\
0 & 1 & 0 \\
0 & 0 & 0
\end{matrix} \right).
\end{align}
The maximum QFI corresponds to its maximum eigenvalue,
\begin{align}\label{SMeq: QFICSS}
F_Q[ |\psi_{\rm CSS} \rangle , \mathbf{G} ] = \lambda_{\max} \left( \boldsymbol{\Gamma}_Q [ |\psi_{\rm CSS} \rangle , \mathbf{G} ] \right) = N.
\end{align}
The optimal vector for the generator $\vec{n}_{\rm opt}$ can be any direction on the $xy$-plane.  
We consider $\hat{G}= \cos{(\theta_{\vec{n}})} \hat{S}_x + \sin{(\theta_{\vec{n}})} \hat{S}_y$ as the optimal generator with $n_x^2+n_y^2=1$. The pure-state saturation condition reads
\begin{align}\label{SMeq: SaturationCSS}
\left( \hat{M} - \langle \hat{M} \rangle \right) |\psi_{\rm CSS} \rangle &= i c \left(\cos{(\theta_{\vec{n}})} \hat{S}_x + \sin{(\theta_{\vec{n}})} \hat{S}_y \right) |\psi_{\rm CSS} \rangle \nonumber \\
& = ic  \frac{\sqrt{N}}{2} \left( \cos{(\theta_{\vec{n}} )} + i \sin{(\theta_{\vec{n}} )} \right) |j,j-1\rangle.
\end{align}
The linear measurement set includes
\begin{align}
\mathbf{M}_{(1)} &= \Big\{ \hat{S}_x, \hat{S}_y, \hat{S}_z  \Big\}.
\end{align}
To satisfy the saturation condition in Eq.~\eqref{SMeq: SaturationCSS}, the measurement operator acting on $|\psi_{\rm CSS} \rangle$ must yield only the $|j, j-1\rangle$ components. Therefore, it is sufficient to consider 2 operators, 
\begin{align}
\hat{S}_x |j,j\rangle &= \frac{\sqrt{N}}{2} |j,j-1\rangle, \\
\hat{S}_y |j,j\rangle &= \frac{i\sqrt{N}}{2} |j,j-1\rangle. 
\end{align}
The measurement can be expressed in terms of the linear combination, 
\begin{align}
\hat{M}_{\rm CSS} &= \tilde{m}_x \hat{S}_x + \tilde{m}_y \hat{S}_y,
\end{align}
where $\tilde{m}_{\alpha}$ denotes a real prefactor of the  unnormalized vector $\vec{m}_{\rm opt}$. Since $\langle \hat{S}_x \rangle = \langle \hat{S}_y \rangle =0$, Eq.~\eqref{SMeq: SaturationCSS} becomes 
\begin{align}
\hat{M}_{\rm CSS}|j,j\rangle = \frac{\sqrt{N}}{2} \left( \tilde{m}_x+ i \tilde{m}_y \right) |j,j-1\rangle = i c \frac{\sqrt{N}}{2} \left( \cos{(\theta_{\vec{n}}) + i\sin{(\theta_{\vec{n}})} } \right) |j,j-1\rangle.
\end{align}
This gives $\tilde{m}_x = - c \sin{(\theta_{\vec{n}})}$ and $\tilde{m}_y = c \cos{(\theta_{\vec{n}})}$. The optimal measurement operator with the normalization coefficients is $\hat{M}_{\rm opt} = -\sin{(\theta_{\vec{n}})} \hat{S}_x + \cos{(\theta_{\vec{n}})} \hat{S}_y$, whose direction is orthogonal to that of the phase generator, i.e., $\vec{n}_{\rm opt}^T \cdot \vec{m}_{\rm opt}=0$.

\subsubsection{2. Dicke states}

The Dicke state can be expressed in the collective-spin basis as
\begin{align}
|\psi_{\rm Dicke} \rangle = |j,m\rangle,
\end{align}
Alternatively, in the Dicke basis, it reads $|\psi_{\rm Dicke} \rangle = |K,N-K\rangle =|K\rangle $, with $K=0,1,\cdots, N$ denoting the number of excited atoms. For $m=-j,j$, they reduce to the CSS states. In the following, we consider $-j<m<j$, i.e., $0<K<N$.

For $\mathbf{G}=\{\hat{S}_x, \hat{S}_y, \hat{S}_z \}$, the covariance matrix of the QFI for the Dicke state is
\begin{align}
\boldsymbol{\Gamma}_Q [ |\psi_{\rm Dicke} \rangle , \mathbf{G} ] &= (N + 2K (N-K) )
\left( \begin{matrix}
1 & 0 & 0 \\
0 & 1 & 0 \\
0 & 0 & 0
\end{matrix} \right).
\end{align}
The maximum QFI corresponds to its maximum eigenvalue,
\begin{align}\label{SMeq: QFIDicke}
F_Q[ |\psi_{\rm Dicke} \rangle , \mathbf{G} ] = \lambda_{\max} \left( \boldsymbol{\Gamma}_Q [ |\psi_{\rm Dicke} \rangle , \mathbf{G} ] \right) = N + 2K (N-K).
\end{align}
The optimal vector for the generator $\vec{n}_{\rm opt}$ can be any direction on the $xy$-plane.

In the following, we demonstrate that the metrological rank is $k^{\star}(|\psi_{\rm Dicke}\rangle)=2$. Without loss of generality, we consider $\hat{G}=\hat{S}_x$ as the optimal generator. The pure-state saturation condition reads
\begin{align}\label{SMeq: SaturationDicke}
\left( \hat{M} - \langle \hat{M} \rangle \right) |\psi_{\rm Dicke} \rangle &= i c \hat{S}_x |\psi_{\rm Dicke} \rangle \nonumber \\
&= ic \frac{1}{2} \left( c_+ |j, m+1\rangle + c_- |j,m-1\rangle \right).
\end{align}
The second-order measurement set includes
\begin{align}
\mathbf{M}_{(2)} &= \Big\{ \hat{S}_x, \hat{S}_y, \hat{S}_z, \hat{S}^2_x, \hat{S}^2_y, \hat{S}^2_z, \mathcal{S}\left( \hat{S}_x \hat{S}_y \right), \mathcal{S}\left( \hat{S}_x \hat{S}_z \right), \mathcal{S}\left( \hat{S}_y \hat{S}_z \right)  \Big\}.
\end{align}
To satisfy the saturation condition in Eq.~\eqref{SMeq: SaturationDicke}, the measurement operator acting on $|\psi_{\rm Dicke} \rangle$ must yield only the $|j, m\pm 1\rangle$ components. Therefore, it is sufficient to consider four operators in $\mathbf{M}_{(2)}$, 
\begin{align}
\hat{S}_x |j,m\rangle &= \frac{1}{2}\left[ c_+|j,m+1\rangle + c_-|j,m-1\rangle \right], \\
\hat{S}_y |j,m\rangle &= \frac{1}{2i}\left[ c_+|j,m+1\rangle - c_-|j,m-1\rangle \right] , \\
\mathcal{S}\left( \hat{S}_x \hat{S}_z \right) |j,m\rangle &= \frac{1}{4} \left[ (2m+1)c_+ |j,m+1\rangle + (2m-1)c_-|j,m-1\rangle \right], \\
\mathcal{S}\left( \hat{S}_y \hat{S}_z \right) |j,m\rangle &= \frac{1}{4i} \left[ (2m+1)c_+ |j,m+1\rangle - (2m-1)c_-|j,m-1\rangle \right].
\end{align}
The measurement can be expressed in terms of the linear combination of the four operators,
\begin{align}
\hat{M} &= \tilde{m}_x \hat{S}_x + \tilde{m}_y \hat{S}_y + \tilde{m}_{xz} \mathcal{S}\left( \hat{S}_x \hat{S}_z \right) + \tilde{m}_{yz} \mathcal{S}\left( \hat{S}_y \hat{S}_z \right),
\end{align}
where $\tilde{m}_{\alpha}$ denotes a real prefactor of the unnormalized vector $\vec{m}_{\rm opt}$. Since the expectation values for four operators are all zeros, Eq.~\eqref{SMeq: SaturationDicke} becomes $\hat{M} |j,m\rangle = i c \hat{S}_x |j,m\rangle$. Considering the equivalence of the real and imaginary parts for $|j,m\pm 1\rangle$ components, respectively, we derive four equalities from the saturation condition,
\begin{align} \label{SMeq:proveDicke1}
\frac{ \tilde{m}_x }{2} + \frac{(2m+1) \tilde{m}_{xz} }{4} &= 0, \\  \label{SMeq:proveDicke2}
-\frac{\tilde{m}_y }{2} - \frac{(2m+1) \tilde{m}_{yz} }{4} &= \frac{c}{2} , \\  \label{SMeq:proveDicke3}
\frac{\tilde{m}_x }{2} + \frac{(2m-1)\tilde{m}_{xz} }{4} &= 0 \quad, \\  \label{SMeq:proveDicke4}
\frac{\tilde{m}_y }{2} + \frac{(2m-1)\tilde{m}_{yz} }{4} &= \frac{c}{2} .
\end{align}
Their solutions are $\tilde{m}_x=\tilde{m}_{xz}=0$, $\tilde{m}_y=2cm$, and $\tilde{m}_{yz}=-2c$. As a result, the optimal measurement to satisfy Eq.~\eqref{SMeq: SaturationDicke} is $\hat{M}_{\rm opt}= \mathcal{C} \left(2cm \hat{S}_y - 2c \mathcal{S}(\hat{S}_y \hat{S}_z) \right) $ with a normalization coefficient $\mathcal{C}$.

We then show that Eq.~\eqref{SMeq: SaturationDicke} can not be satisfied by any linear measurement. In this case, we consider two linear operators, $\hat{S}_x$ and $\hat{S}_y$, which yield only $|j,m\pm 1\rangle$. With $\tilde{m}_{xz} = \tilde{m}_{yz} =0$, Eqs.~\eqref{SMeq:proveDicke1}-\eqref{SMeq:proveDicke4} require $\tilde{m}_x=0$ and $\tilde{m}_y=\pm c$. Since $c$ is a nonzero real number, a valid solution does not exist.

To calculate the linear squeezing parameter, we can construct the moment matrix in Eq.~\eqref{SMeq:MomentM}
\begin{align}
\mathcal{M}[|\psi_{\rm Dicke} \rangle ,\mathbf{G},\mathbf{M}_{(1)}] = \frac{ \left( K- N/2 \right)^2 }{ \left( N + 2K (N-K) \right)/4 } 
\left( \begin{matrix}
1 & 0 & 0 \\
0 & 1 & 0 \\
0 & 0 & 0
\end{matrix} \right).
\end{align}
The maximum linear squeezing parameter corresponds to its maximum eigenvalue,
\begin{align}
\chi_{(1)}^{-2}[|\psi_{\rm Dicke} \rangle, \mathbf{G}, \mathbf{M}_{(1)}] = \lambda_{\max}\left( \mathcal{M}[|\psi_{\rm Dicke} \rangle ,\mathbf{G},\mathbf{M}_{(1)}] \right) = \frac{ \left( 2K- N \right)^2 }{ N + 2K (N-K) },
\end{align}
yielding $\chi_{(1)}^{-2}[|\psi_{\rm Dicke} \rangle, \mathbf{G}, \mathbf{M}_{(1)}]<F_Q[|\psi_{\rm Dicke} \rangle, \mathbf{G}]$. Therefore, we prove that for Dicke states $|\psi_{\rm Dicke}\rangle$ with $0<K<N$, the minimum order of measurement to full extract the QFI is $k^{\star}[|\psi_{\rm Dicke} \rangle, \mathbf{G}]=2$.

\subsubsection{3. NOON states}

The NOON state in the collective-spin basis is
\begin{align}
|\psi_{\rm NOON} \rangle = \frac{1}{\sqrt{2}} \left( |j,-j\rangle + |j,j\rangle \right),
\end{align}
which can be equivalently expressed in the Dicke basis as $|\psi_{\rm NOON} \rangle =  \frac{1}{\sqrt{2}} \left( |0\rangle + |N\rangle \right)$.
The collective operators act as
\begin{align}
\hat{S}_x  |\psi_{\rm NOON} \rangle &= \frac{\sqrt{N}}{ 2\sqrt{2}} \left( |j,j-1\rangle + |j,1-j\rangle \right), \\
\hat{S}_y  |\psi_{\rm NOON} \rangle &= \frac{i\sqrt{N}}{ 2\sqrt{2}} \left( |j,j-1\rangle - |j,1-j\rangle \right), \\
\hat{S}_z  |\psi_{\rm NOON} \rangle &= \frac{N}{ 2\sqrt{2}} \left( |j,j\rangle - |j,-j\rangle \right).
\end{align}

The covariance matrix of the QFI for the NOON state is
\begin{align}
\boldsymbol{\Gamma}_Q [ |\psi_{\rm NOON} \rangle , \mathbf{G} ] &= 
\left( \begin{matrix}
N & 0 & 0 \\
0 & N & 0 \\
0 & 0 & N^2
\end{matrix} \right).
\end{align}
The maximum QFI corresponds to its maximum eigenvalue,
\begin{align}\label{SMeq: QFINOON}
F_Q[ |\psi_{\rm NOON} \rangle , \mathbf{G} ] = \lambda_{\max} \left( \boldsymbol{\Gamma}_Q [ |\psi_{\rm NOON} \rangle , \mathbf{G} ] \right) = N^2.
\end{align}
The optimal generator is $\hat{G}=\hat{S}_z$.

In the following, we demonstrate that the metrological rank is $k^{\star}(|\psi_{\rm NOON}\rangle)=N$. The pure-state saturation condition reads
\begin{align}\label{SMeq: SaturationNOON}
\left( \hat{M} - \langle \hat{M} \rangle \right) |\psi_{\rm NOON} \rangle &= i c \hat{S}_z |\psi_{\rm NOON} \rangle \nonumber \\
&= ic \frac{1}{\sqrt{2}} \left( -j |j, -j\rangle + j|j,j\rangle \right),
\end{align}
where we use $\langle \psi_{\rm NOON}| \hat{S}_z| \psi_{\rm NOON} \rangle =0$. Eq.~\eqref{SMeq: SaturationNOON} requires that the measurement acting on $|\psi_{\rm NOON} \rangle$ must yield only the $|j, \pm j\rangle$ components. Based on $\hat{S}_+^N = N! |j\rangle \langle -j|$ and $\hat{S}_-^N = N! |-j\rangle \langle j|$, we first construct the measurement in terms of raising and lowering operators,
\begin{align}\label{SMeq:MoptNOONrl}
\hat{M}_{\rm NOON} = \frac{ \hat{S}_+^N - \hat{S}_-^N }{2i} = i \frac{N!}{2} \left( -|j\rangle \langle -j| + |-j\rangle \langle j| \right).
\end{align}
Using $\hat{M}_{\rm NOON}|\psi_{\rm NOON}\rangle = -i \frac{N!}{2\sqrt{2}} (|j,j\rangle - |j,-j\rangle) $ and $\langle \hat{M}_{\rm NOON} \rangle=0$, we find that this operator satisfies the saturation condition in Eq.~\eqref{SMeq: SaturationNOON} by choosing the coefficient $c= -(N-1)!$.
Then, using $\hat{S}_{\pm} = \hat{S}_x \pm i \hat{S}_y$, we write
\begin{align}
\hat{S}_{\pm}^N &= \sum_{a=0}^N \binom{N}{a} (\pm i)^a \mathcal{S}\left( \hat{S}_x^{N-a} \hat{S}_y^a \right),
\end{align}
so that we can reexpress Eq.~\eqref{SMeq:MoptNOONrl} by the polynomial of $\{ \hat{S}_x, \hat{S}_y\}$ of degree $N$,
\begin{align}
\hat{M}_{\rm NOON} &= \sum_{a=1,3,\cdots,N-1} \binom{N}{a} (-1)^{(a-1)/2} \mathcal{S}\left( \hat{S}_x^{N-a} \hat{S}_y^a \right).
\end{align}
As a result, the optimal measurement to satisfy Eq.~\eqref{SMeq: SaturationNOON} is $\hat{M}_{\rm opt}= \mathcal{C} \hat{M}_{\rm NOON} $ with a normalization coefficient $\mathcal{C}$.

We now investigate the accessible sensitivities for $k<N$.
For linear measurements, $k=1$, the commutator matrix becomes a zero matrix since $\langle \hat{S}_x \rangle = \langle \hat{S}_y \rangle = \langle \hat{S}_z \rangle =0$, yielding 
\begin{align}
\chi_{(1)}^{-2} [|\psi_{\rm NOON} \rangle, \mathbf{G}, \mathbf{M}_{(1)} ] &=0.
\end{align}
For $1<k<N$, if the optimal generator is chosen, $\hat{G} = \hat{S}_z$, the commutator between the generator and the measurement $\hat{M}$ is zero
\begin{align}
    \langle [ \hat{M}, \hat{S}_z  ] \rangle = j \left( \langle -j| \hat{M} |j\rangle - \langle j| \hat{M} |-j\rangle \right) =0.
\end{align}
This is due to the fact that, for $\hat{M}\in \text{span} (\mathbf{M}_{(k)}) $, $\langle j,m'| \hat{M}| j,m \rangle =0$ if $|m'-m|>k$. 
Hence no order $k<N$ responds to rotations around $\hat{S}_z$, and we prove that the minimum order of measurement to fully extract the maximum QFI is $k^{\star}[|\psi_{\rm NOON} \rangle, \mathbf{G}]=N$.

However, if a non-optimal generator $\hat{G}=\hat{S}_x$ is chosen in the case of $1<k<N$, Eq.~\eqref{SMeq: SaturationNOON} becomes
\begin{align}\label{SMeq:SaturationNOONSx}
(\hat{M}-\langle \hat{M} \rangle ) |\psi_{\rm NOON} \rangle = ic \hat{S}_x |\psi_{\rm NOON} \rangle = ic \frac{\sqrt{N}}{2\sqrt{2}} (|j,j-1\rangle + |j,1-j\rangle).
\end{align}
Analogously, using $\mathcal{S}(\hat{S}_y \hat{S}_z) |\psi_{\rm NOON} \rangle = i\frac{ \sqrt{N}(N-1) }{4\sqrt{2}} (|j,j-1\rangle + |j,1-j\rangle) $ and $\langle \mathcal{S}(\hat{S}_y \hat{S}_z) \rangle_{\rm NOON}=0$, we find that $\mathcal{S}(\hat{S}_y \hat{S}_z)$ satisfies Eq.~\eqref{SMeq:SaturationNOONSx} with $c=(N-1)/2$. In this case, we find that the resulting sensitivity of NOON state is the shot-noise limit,
\begin{align}
\chi_{(1<k<N)}^{-2} (|\psi_{\rm NOON}\rangle, \hat{S}_x, \mathcal{S} \left( \hat{S}_y \hat{S}_z \right)   ) &= F_Q (|\psi_{\rm NOON} \rangle, \hat{S}_x ) = N.
\end{align}

These results show that, although NOON states are the optimal probe for reaching the Heisenberg limit, they also demand the highest readout cost, $k^{\star}[|\psi_{\rm NOON}\rangle, \mathbf{G}]=N$. When $k=N$ is not accessible in practice, the achievable sensitivity decays to the shot-noise limit for $1<k<N$, and is completely lost at $k=1$.

\subsection{B. $\epsilon$-ranks in lossy OAT, TAT, and TACT dynamics }

Atom loss is a critical source of decoherence in spin ensembles. 
In this section, we investigate the robustness of the $\epsilon$-rank against loss in three typical atomic dynamics~\cite{PezzeRMP2018}, one-axis-twisting (OAT),  twist-and-turn (TAT), and two-axis counter-twisting (TACT) interactions.

\begin{figure*}[t]
	\begin{center}
		\includegraphics[width=\textwidth]{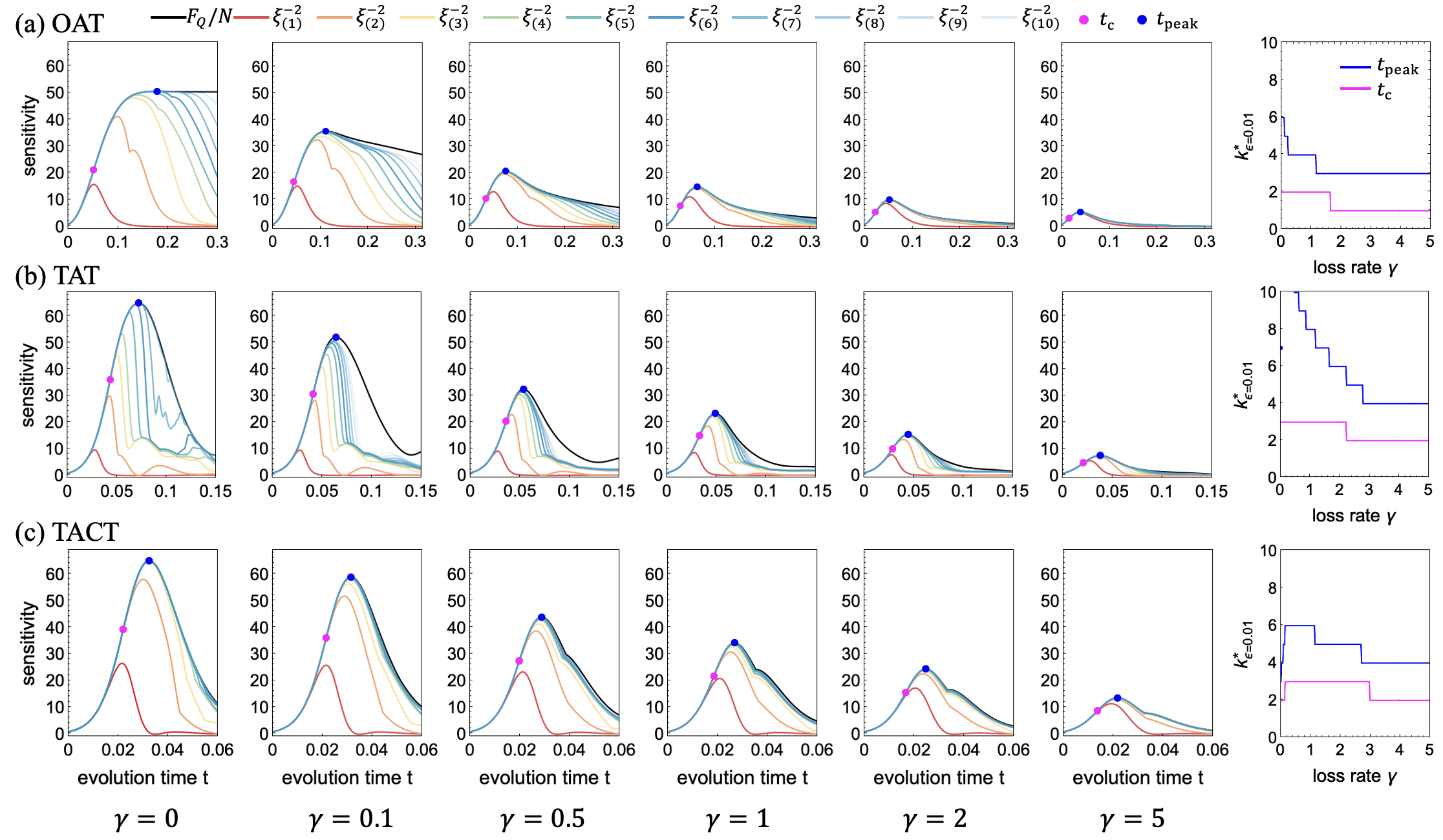}
	\end{center}
	\caption{ The robustness against loss for sensitivities of (a) OAT, (b) TAT, and (c) TACT states.
    We consider spin states with a total atom number $N=100$ and nonlinear strength $\chi_{\rm int}=1$.
    In the left panels, we plot the nonlinear spin squeezing coefficient $\xi_{(k)}^{-2}$ up to $k=10$ and ultimate sensitivity $F_Q/N$ as functions of time $t$ under different loss rates $\gamma$. 
    In the right panels, $\epsilon$-ranks with a small tolerance $\epsilon=0.01$ at $t_{\rm c}$ (magenta lines) and $t_{\rm peak}$ (blue lines) are compared in different interactions. }
	\label{SMfig:spinloss}
\end{figure*}

In ideal scenarios, a pure spin state is generated from the CSS states polarized along the $x$ direction by the Hamiltonian $\hat{H}_{\beta}$, $|\psi_{\beta} (t) \rangle = e^{-i \hat{H}_{\beta} t/ \hbar} |\psi_{\rm CSS} \rangle$. Here, $\beta$ denotes different dynamics, which can be characterized by the Hamiltonians
\begin{align}\label{SMeq:HOAT}
\hat{H}_{\rm OAT} &= \hbar \chi_{\rm int} \hat{S}_z^2 , \\ \label{SMeq:HTAT}
\hat{H}_{\rm TAT} &= \hbar \chi_{\rm int} \left( \hat{S}_z^2 + \frac{N}{2} \hat{S}_x \right) ,\\ \label{SMeq:HTACT}
\hat{H}_{\rm TACT} &= \hbar \chi_{\rm int} \left( \hat{S}_z^2 - \hat{S}_y^2 \right).
\end{align}
We consider the effect of one-body loss on both spin-up and spin-down states, which can be described by the jump operators
\begin{align}
\hat{L}_1=\sqrt{\gamma_1} \hat{a}, \\
\hat{L}_2=\sqrt{\gamma_2} \hat{b},
\end{align}
where $\hat{a} (\hat{b})$ and $\gamma_1(\gamma_2)$ are annihilation operators and loss rates on each state, respectively. 
The Lindblad master equation is
\begin{align}
\frac{d \rho_{\beta}}{ d t} = - \frac{i}{\hbar} \left[\hat{H}_{\beta}, \rho_{\beta} \right] +  \sum_{m=1}^2  \left( \hat{L}_m \rho_{\beta} \hat{L}_m^\dagger - \frac{1}{2} \{ \hat{L}_m^\dagger \hat{L}_m, \rho_{\beta} \}  \right).
\end{align}
Here, the equivalent loss rates on both sides are considered, $\gamma_1 = \gamma_2 =\gamma$.

Using the numerical methods in SM Sec.~I, we obtain the quantum Fisher information $F_Q$ and nonlinear squeezing coefficients $\xi_{(k)}^{-2}$ for the lossy mixed states $\rho_{\beta}$ by systematical optimization over the sets of linear generators and accessible measurement operators. 
In Fig.~\ref{SMfig:spinloss}, we first plot sensitivities as functions of evolution time $t$ under different loss rates.
In each panel, a hierarchy of sensitivities, $\xi_{(1)}^{-2} \leq \xi_{(2)}^{-2} \leq \cdots \leq F_Q/N$, is clearly shown.
As loss increases, both $F_Q$ and $\xi_{(k)}^{-2}$ gradually decay.
Within each dynamics, the maximum QFI at $\gamma=5$  drops to $11\%$, $12\%$ and $21\%$ of their ideal values for OAT, TAT, and TACT states, respectively. Among them, the TACT state exhibits the highest robustness against loss. 

Furthermore, we choose two representative times: $t_{\rm c}$ denotes the time at which the QFI reaches its maximum increasing rate, i.e., $\partial_t^2 F_Q =0$, and $t_{\rm peak}$ corresponds to its first peak, i.e., $\partial_t F_Q =0$. In the right panels in Fig.~\ref{SMfig:spinloss}, we plot the $\epsilon$-ranks with a small tolerance $\epsilon=0.01$ as a function of loss rates $\gamma$ in the three dynamics.
At $t_{\rm c}$ (magenta lines), the states are close to the Gaussian regime, so that their $\epsilon$-ranks are relatively small, $k^{\star}_{\epsilon}(\rho_{\beta}(t_{\rm c}))\leq 3$, within the range of loss rates considered.  
At $t_{\rm peak}$ (blue lines), the states are over-squeezed to highly non-Gaussian, yielding $k^{\star}_{\epsilon}(\rho_{\beta}(t_{\rm peak}))> k^{\star}_{\epsilon}(\rho_{\beta}(t_{\rm c}))$ for any state $\rho_{\beta}$ at the same loss rates.
Interestingly, for TAT and TACT states, $k^{\star}_{\epsilon}(\rho_{\rm TAT}(t_{\rm peak}))$ and $k^{\star}_{\epsilon}(\rho_{\rm TACT}(t_{\rm peak}))$ increase at weak loss rates, and then decay with QFI as loss grows.

\end{widetext}

\end{document}